\documentclass[11pt,letterpaper]{article}
\usepackage[margin=1in]{geometry}

\usepackage{hyperref,url,cite}

\usepackage{graphicx}
\usepackage{float}
\usepackage{subcaption}
\usepackage{amsmath,amsthm,amssymb}
\usepackage[capitalize,noabbrev]{cleveref}
\usepackage{thm-restate}

\usepackage{newtxtext,newtxmath}
\newtheorem{theorem}{Theorem}
\newtheorem*{theorem*}{Theorem}
\newtheorem{lemma}{Lemma}
\newtheorem{claim}[lemma]{Claim}
\newtheorem{proposition}[lemma]{Proposition}

\newtheorem{definition}{Definition}

\DeclareMathOperator{\Div}{\mathsf{div}}
\DeclareMathOperator{\Stellar}{\mathsf{ste}}
\DeclareMathOperator{\barysd}{\mathsf{sd}}
\DeclareMathOperator{\lk}{\mathsf{lk}}
\DeclareMathOperator{\id}{\mathsf{id}}
\DeclareMathOperator{\carr}{\mathsf{carr}}
\DeclareMathOperator{\pre}{\mathsf{pre}}
\DeclareMathOperator{\interior}{\mathsf{interior}}
\DeclareMathOperator{\col}{\mathsf{col}}

\newcommand{\crosspoly}{\hat{\mathcal{O}}}
\newcommand{\calI}{\mathcal{I}}
\newcommand{\calO}{\mathcal{O}}
\newcommand{\calP}{\mathcal{P}}
\newcommand{\calK}{\mathcal{K}}

\begin{document}

\title{Wait-Free Solvability of General Tasks\\
and a New Proof of the Renaming Dichotomy}
\author{Hagit Attiya\footnote{Department of Computer Science, 
        Technion, Israel. \texttt{hagit@cs.technion.ac.il}} 
        \and Ami Paz\footnote{LISN, CNRS \& Paris-Saclay University, France. \texttt{ami.paz@lisn.fr}}}
\date{}
\maketitle

\begin{abstract}
We present a new characterization for the wait-free solvability of general
chromatic tasks.
A distributed task $(\calI,\calO,\Delta)$ is wait-free solvable 
if and only if 
there exists a piecewise-linear map $f:|\calI|\to|\calO|$ that respects the task
specification~$\Delta$ and is \emph{finite-to-one}:
for every point $y \in |\calO|$ the set $f^{-1}(y)$ is finite.
This gives a topological solvability criterion stated
entirely in terms of the input and output complexes, 
without quantification over chromatic subdivisions.
Complementing the extensively-studied class of colorless tasks, 
our characterization applies to arbitrary tasks and to any number of processes.

As a substantial application, we obtain a new, unified proof of the renaming dichotomy: 
for $n$ processes, $(2n-2)$-renaming is solvable if and only if $n$ is not a prime power. 
The two directions arise from the same algebraic conditions on a candidate map,
and more concretely, on the chain map associated with it.
When $n$ is a power of a prime, these conditions lead to a contradiction, 
while for non-prime-powers a classical number-theoretic property of binomial coefficients 
permits a chain map, which is
then realized by a PL finite-to-one map.
This illustrates how the characterization makes techniques from
algebraic and geometric topology directly available for distributed computing reasoning.
\end{abstract}

\thispagestyle{empty}
\setcounter{page}{0}
\clearpage
\tableofcontents 
\thispagestyle{empty}
\setcounter{page}{0}
\clearpage
\section{Introduction}
Distributed computing studies how a set of processes,
each of which has only a local view of the global system configuration,
can cooperate to solve \emph{distributed tasks}.
In a task, each process starts with an input,
communicates with the other processes according to a protocol in some system model, 
and must eventually decide on an output; 
the collection of process decisions constitutes a (global) output configuration, 
and the task specifies which output configurations are allowed 
for each input configuration.
A task is \emph{solvable} in a given model if there is a protocol
that always produces an allowed output configuration, 
for every allowed input configuration
and every execution permitted by the model.

Understanding which tasks are solvable is important because
it reveals the inherent power and limitations of the model:
impossibility results show that no algorithm can overcome certain
forms of asynchrony or failure, while solvability characterizations
explain the structural reasons why some distributed problems
can be solved and others cannot.

\begin{figure}[b]
	\centering
	\includegraphics[width=12cm]{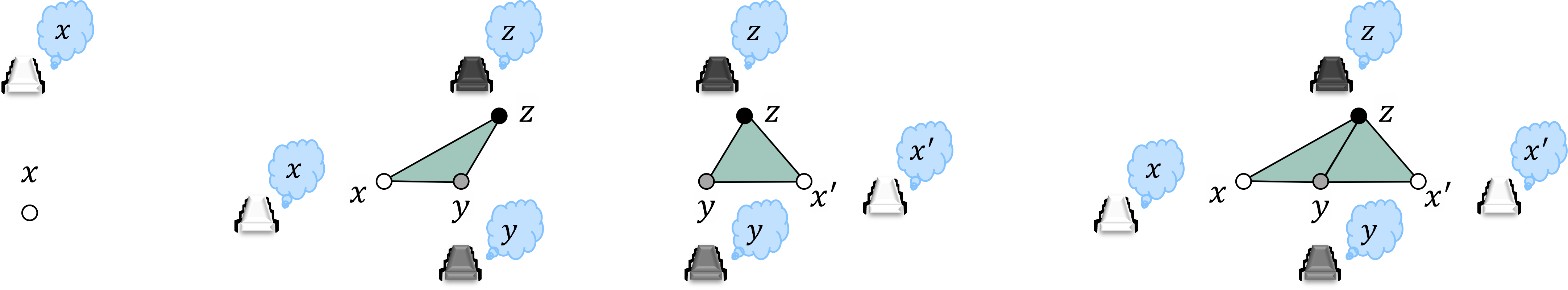}
	\caption{A vertex represents the local state of one process (left).
A simplex represents a compatible collection of local states, namely a possible global configuration (the two central triangles).  
Two simplices that share a face (right) represent two configurations
that are indistinguishable to the processes whose vertices lie in the shared face:
those processes have the same local states in both configurations.}
	\label{fig:configurations-intro}
\end{figure}

Reasoning about solvability requires representing not only individual process states,
but also which sets of local states can arise together.
\emph{Topological} methods provide exactly such a representation:
a global configuration is modeled as a simplex whose vertices record
the local states of the participating processes.
Figure~\ref{fig:configurations-intro} illustrates this idea:
vertices represent local states, simplices represent global configurations,
and faces shared between simplices capture indistinguishability between configurations.

\begin{figure}
	\centering
	\includegraphics[width=13cm]{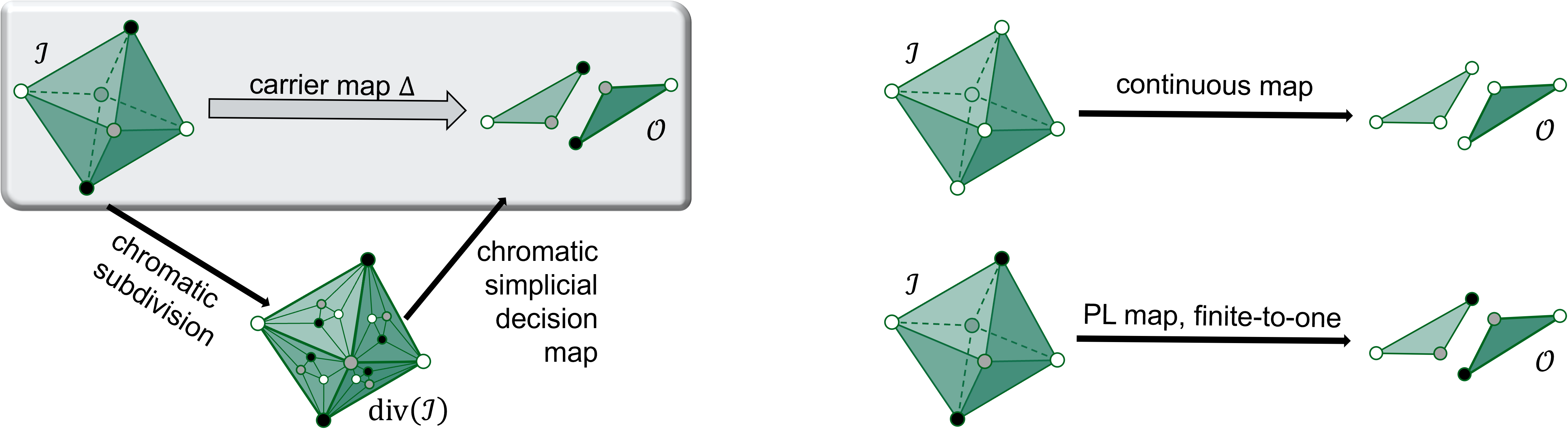}
	\caption{%
    \textbf{Left}: schematic view of the ACT;
    a task is solvable exactly when there is a chromatic simplicial decision map from some chromatic subdivision $\Div(\calI)$ of the input complex $\calI$ to the output complex $\calO$ that is carried by the task specification $\Delta$.\\
\textbf{Top right}: the characterization for colorless tasks;
a task is solvable exactly when there is a continuous map from $|\calI|$ to $|\calO|$ that is carried by $\Delta$.\\
\textbf{Bottom right}: our new characterization for general tasks;
a task is solvable exactly when there is a piecewise-linear map from $|\calI|$ to $|\calO|$ that is finite-to-one and is carried by $\Delta$.}
	\label{fig:schematic-ACT-others}
\end{figure}

Within this framework, 
a task $(\calI,\calO,\Delta)$ is modeled by a pair of
\emph{chromatic} simplicial complexes $\calI,\calO$,
colored by process identifiers, together with a \emph{carrier map}
$\Delta$ that assigns to each input simplex (configuration) $\sigma\in \calI$
a subcomplex $\Delta(\sigma)\subseteq \calO$ of permitted output configurations.
(See the framed box at the top left of Figure~\ref{fig:schematic-ACT-others}.)
In this language, solving a task amounts to producing, 
for every possible input configuration and every execution allowed by the model, 
an allowed output configuration while preserving process identifiers.

An important outcome of this approach is that solvability questions can sometimes 
be reduced to the existence of well-structured maps between polyhedra: 
impossibility becomes the nonexistence of such a map, while algorithms arise 
from explicit constructions~\cite{HerlihyS93,SaksZ93,BorowskyG93}
(see also~\cite{Kozlov2013}).

The celebrated \emph{asynchronous computability theorem} (\emph{ACT})~\cite{HerlihyS99} (and its
variants~\cite{HerlihyKR13,HoestS2006}) characterizes solvability \emph{indirectly}.
This theorem is stated in the asynchronous shared memory model, 
where processes communicate through read/write registers, 
and protocols must be deterministic and wait-free, 
that is, each process terminates regardless of the behavior of other processes.
Rather than relating the input and output complexes directly, 
the ACT asserts the existence of a chromatic subdivision of $\calI$
and requires a chromatic \emph{simplicial map} from this 
subdivision to the output complex $\calO$, 
which respects $\Delta$.
(Figure~\ref{fig:schematic-ACT-others}(left).)

The crux of the proof of the ACT is relating 
iterated standard chromatic subdivisions and wait-free solvability.
The technically involved part of this work is showing that not only an 
\emph{iterated, standard} chromatic subdivision suffices for proving task solvability,
but \emph{any} chromatic subdivision does as well. 
Consequently, in order to prove non-solvability using the ACT, 
one has to rule out the existence 
of an appropriate map from \emph{any} chromatic subdivision, 
that is, to rule out all possible refinements.

When tasks are \emph{colorless}, that is, when process identities play no role,
one can avoid quantifying over all possible subdivisions and obtain a particularly crisp formulation:
a colorless task $(\calI,\calO,\Delta)$ is solvable if and only if there exists a continuous map 
from the geometric realization of $\calI$ to the geometric realization of $\calO$, which respects the task specification~$\Delta$~\cite[Theorem~4.3]{HerlihyR10}, \cite[Theorem~4.3.1]{HerlihyKR13}.
(See top right of Figure~\ref{fig:schematic-ACT-others}.)
Unfortunately, there is no comparable direct formulation for general \emph{chromatic} tasks 
(that are not colorless, and are sometimes called \emph{colored}),
and finding one has remained elusive.

\subsection{A New Solvability Characterization}

The goal of this paper is to obtain a direct solvability criterion for general chromatic tasks,
stated in terms of maps between the original realizations,
in the same spirit as the known criterion for colorless tasks.
Such a characterization should avoid explicit quantification over subdivisions in its
statement (naturally,  subdivisions may appear in the proof as a technical tool).
Concretely, we seek a condition on such a map,
defined directly on $|\calI|$, $|\calO|$ and $\Delta$, that captures solvability.

Our first main result identifies such a property: 
a $\Delta$-carried piecewise-linear map $f$ that is \emph{finite-to-one}, i.e., for every $y \in |\calO|$ the set $f^{-1}(y)$ is finite.
Piecewise-linear (PL) maps~\cite{RourkeSanderson1982PL,Hudson1969} 
are particularly well-structured continuous maps 
amenable to a large collection of technical tools.
Complementing this, the finite-to-one property ensures
that this PL map does not collapse the dimensions of simplices, 
allowing to carefully refine the map structure.
We prove the following
(see bottom right of Figure~\ref{fig:schematic-ACT-others}):  

\begin{restatable}{theorem}{MainCharacter}
\label{thm:main}
A task $(\calI,\calO,\Delta)$ is wait-free solvable if and only if there exists a PL finite-to-one map $f:|\calI|\to|\calO|$ that is carried by $\Delta$.
\end{restatable}

\subsection*{The Main Ideas of Our Characterization Proof}

Our characterization is compact, but establishing it requires combining tools from PL topology, algebraic topology, and direct colored subdivision constructions.
The more delicate direction is ``if'': assuming a $\Delta$-carried PL map $f:|\calI|\to|\calO|$ that is finite-to-one, we construct a wait-free protocol solving $(\calI,\calO,\Delta)$.
At a high level, this argument proceeds as follows:

\begin{enumerate}
\item \textbf{Make $f$ simplicial on suitable subdivisions.}
Using standard PL topology results, we obtain subdivisions $\Div(\calI)$ and
$\Div(\calO)$ on which $f$ is simplicial.
The vertices of the subdivision $\Div(\calI)$ are assigned a coloring that is  
\emph{Sperner} relative to $\calI$ (vertices are
colored only by process identifiers present in the carrier face).
Moreover, the color of every vertex of the subdivision appears in the carrier of its image under $f$.
Nevertheless, this coloring is not necessarily \emph{proper} (having distinct colors on every simplex).
Throughout this step the map $f$ is unchanged, hence it remains $\Delta$-carried.

\item \textbf{Refine to a proper Sperner coloring.}
We further refine $\Div(\calI)$ by a sequence of stellar
subdivisions, extending the coloring to the new vertices so that
the final coloring is both proper and Sperner, while assigning each refinement vertex a color appearing in the carrier of its image under $f$.
This is the main
combinatorial ingredient of the proof.  A crucial constraint comes
from the finite-to-one property: a simplex of dimension $d$ cannot
be mapped by $f$ into a simplex of dimension smaller than~$d$.
We prove this directly in our setting, and use it throughout the
refinement procedure to control which colors can be assigned.

\item \textbf{Extract a chromatic decision map.}
The color of every vertex $v$ of the resulting chromatic subdivision is the color of some vertex in $\carr_{\calO}(f(|v|))$, 
the carrier of its image under $f$.
The vertex of that color in $\carr_{\calO}(f(|v|))$ is unique since $\calO$ is chromatic, and we map $v$ to it,
thus defining a new map $\phi'$ from the chromatic subdivision of $\calI$ to $\calO$ that is both simplicial and color-preserving.
Using that the original map $f$ is $\Delta$-carried, we show that $\phi'$ is also carried by $\Delta$.

\item \textbf{From $\phi'$ to a protocol.}
Finally, the ACT implies that the existence of a $\Delta$-carried chromatic simplicial map $\phi'$ from a chromatic subdivision of
$\calI$ to $\calO$ yields a wait-free protocol solving the task.
\end{enumerate}

The proof of the converse direction (Section~\ref{sec:alg-to-map}) first uses the ACT to show that the solvability of a task $(\calI,\calO,\Delta)$ implies the existence of a chromatic simplicial map from a finite chromatic subdivision of~$\calI$ to~$\calO$ that is carried by $\Delta$.
The geometric realization of this map is
a PL map from $|\calI|$ to $|\calO|$,
which can be shown to also be carried by $\Delta$.
Finally, the fact that the simplicial map is chromatic is used to derive the finite-to-one property. 

\subsection*{Comparison with Related Characterizations}

The topological approach to distributed computability was initiated by 
the early impossibility results of Herlihy and Shavit~\cite{HerlihyS93}, 
Borowsky and Gafni~\cite{BorowskyG93}, Saks and Zaharoglou~\cite{SaksZ93}, among others (e.g.~\cite{BiranMZ1990}).
The central structural result in this line is the
\emph{Asynchronous Computability Theorem} (ACT)~\cite{HerlihyS99}, discussed above.
A standard presentation of this framework appears in Herlihy, Kozlov, and Rajsbaum~\cite{HerlihyKR13}.

Our work is closest in spirit to the ``continuous-map'' characterizations known 
for \emph{colorless} tasks, in which process identifiers play no role.
For colorless tasks, solvability in the read-write model is characterized directly in terms of continuous maps between geometric realizations that respect the task specification~\cite{HerlihyR10,HerlihyKR13}.
In a similar manner, our characterization uses classical notions from topology: 
PL finite-to-one maps subject to a standard carrier constraint.
Its statement avoids the specialized notions of 
chromatic subdivisions and color-preserving simplicial maps used in past work.
Specifically, we replace the explicit quantification over chromatic subdivisions in the ACT 
by an existence condition on a map between the original complexes.

One line of work characterizing solvability of general tasks 
gives a \emph{sufficient} condition for task solvability (\cite{GafniKM14,SaraphHG18} 
and~\cite[Section~11.5]{HerlihyKR13}).
Roughly speaking, a task $(\calI,\calO,\Delta)$ is solvable if 
it admits a continuous map carried by $\Delta$ and
for each $\sigma\in\calI$, $\Delta(\sigma)$ is link connected.
Such local conditions are not in general necessary: 
topology-based impossibility results in distributed computing
bear a global nature~\cite{AlistarhAEGZ23,AttiyaCR23,AttiyaFPR25},
while this is a local condition. 
Concretely, a solution may be able to avoid parts of the output complex where the link connectivity condition fails.

In the case of three processes, a recent work~\cite{AttiyaFPR2025} characterizes 
task solvability 
by the existence of a continuous map that avoids local \emph{articulation points}.
For a simplex $\sigma\in\calI$, a point $y\in|\Delta(\sigma)|$ is an articulation point if removing it locally disconnects $\Delta(\sigma)$ (in well-defined topological terms that we omit here). 
The work shows that, after some technical deformations of $\calO$ and $\Delta$,
a task is solvable if and only if there exists a continuous map from $|\calI|$ to (the deformed) $|\calO|$ that respects (the deformed) $\Delta$ and avoids going ``through'' any articulation point.
This nicely fits our characterization when specialized to three processes:
roughly, a continuous map from $|\calI|$ to $|\calO|$ that maps through a local articulation point cannot be finite-to-one.

Rincon Galeana, Rajsbaum, and Schmid~\cite{GaleanaR022} attempt to characterize wait-free solvability using continuous maps,
with an extra local chromatic condition on neighborhood images.
Our characterization applies directly to standard tasks,
and uses the classical geometric requirements of piecewise linearity and finite preimages.
Appendix~\ref{sec:continuous-counterexample} presents an unsolvable task and an associated continuous map that appears to satisfy the chromatic condition as stated in~\cite{GaleanaR022}.
Recent discussions with the authors of~\cite{GaleanaR022} suggest that the published definition does not capture the intended requirement, which is that the image of any point may not have fewer colors in its carrier than the point itself. 
Our map would fail to satisfy that requirement, which would explain the apparent discrepancy.

\subsection{A New Proof for the Renaming Dichotomy}

\emph{Renaming} is one of the most studied chromatic tasks~\cite{AttiyaBDPR90}.
In $M$-renaming, processes starting with distinct identifiers 
must choose new distinct names in $\{1,\ldots,M\}$.
The seminal work of Herlihy and Shavit, which introduced the use of topology in distributed computing, 
had renaming as one of their main applications.
However, the inherent symmetry of the problem, as well as the need for a chromatic subdivision, made applying the ACT directly to renaming very challenging technically. 

Our second main result is applying our characterization theorem for studying renaming.
We circumvent both the symmetry and chromaticity, and apply our theorem to recast renaming as a question about mappings between rather simple simplicial complexes (see \cref{fig:WSB-definition} below).
We thus reprove, using classical mathematical tools, the following renaming solvability condition:
in an $n$-process system, $(2n-2)$-renaming is wait-free solvable 
if and only if $n$ is not a prime power~\cite{CastanedaRajsbaum2010,CastanedaRajsbaum2012}.

To prove this, we first use a classical $(2n-1)$-renaming algorithm (cf.~\cite{AWbook}) 
to rename the process identifiers to the slightly larger range $\{1,\ldots,2n-1\}$ thus avoiding the symmetry restrictions.
We then reduce the problem to a \emph{weak symmetry breaking} (WSB) task,
in which processes decide on binary outputs, 
where all $n$ processes deciding on the same value is forbidden.
Our second main result is:

\begin{restatable}{theorem}{WSBthm}  
\label{thm:WSB solvability}
The WSB and $(2n-2)$-renaming tasks are wait-free solvable in an $n$-process system if and only if $n$ is not a prime power. 
\end{restatable}

\subsection*{The Main Ideas of Our Renaming Proof}

Our formalization of the WSB task gives input and output complexes with a particularly simple combinatorial structure: 
$\calI$ is the $(n-1)$-skeleton of the simplex $\{p_1,\ldots,p_{2n-1}\}$, 
and $\calO$ is the $(n-1)$-skeleton of the boundary of 
the cross-polytope $\{p_1,\ldots,p_{2n-1}\} \times \{0,1\}$, 
with all monochromatic $(n-1)$-simplices removed.
The carrier map $\Delta$ merely requires process identifiers to be preserved.
Thus, our task solvability characterization allows us to recast renaming solvability in a clean and simple mathematical form:
is there a PL map $f:|\calI|\to|\calO|$ that is carried by $\Delta$ and is finite-to-one?

A carried continuous map between these complexes induces an integral chain map,
which records, with signs, how input faces cover output faces.
The chain-map identities translate into a system of integer equations.
These equations underlie both directions of the renaming dichotomy.  
When $n=p^k$ is a prime power, 
summing these equations and reducing modulo $p$ yields a contradiction.
In the converse direction, when $n$ is not a prime power, 
the intermediate binomial coefficients have gcd one,
and B\'ezout's identity gives a carried chain map; 
an argument tailored to these particular complexes then realizes 
the chain map geometrically using degree theory; 
relative general position makes the resulting map PL and finite-to-one.

Besides giving a more direct and unified proof of the known renaming dichotomy, 
this application illustrates a broader motivation for our characterization.  
By replacing explicit reasoning about chromatic subdivisions with a direct mapping problem 
between polyhedra, 
it makes available techniques from algebraic and geometric topology that are 
less apparent in the usual formulation of task solvability.

\subsection*{Comparison with Related Proofs}

Our proof draws on an approach that has proved fruitful in recent work 
on the topological Tverberg problem~\cite{BaranySoberon2018,Skopenkov2018}:
\emph{(a)} translate a combinatorial question into the existence of a constrained continuous map, 
\emph{(b)} replace the map by an algebraic obstruction, 
\emph{(c)} exploit the arithmetic distinction between prime powers
and non-prime-powers to analyze this obstruction, 
and finally, \emph{(d)} realize an algebraic solution geometrically.  
In the Tverberg setting, this paradigm appears
in \"Ozaydin's equivariant obstruction argument~\cite{Ozaydin1987}, 
in the higher-multiplicity Whitney trick of Mabillard and Wagner~\cite{MabillardWagner2015}, 
and in the use of the constraint method to find counterexamples 
to the topological Tverberg conjecture~\cite{BFZ2014,Frick2015}.
While we do not use the equivariant obstruction theory, 
deleted-product machinery, or Whitney trick of the Tverberg literature,
the proof follows a closely related algebraic-obstruction and realization strategy.

The history of the renaming result makes the present proof especially
interesting.  The original topological lower bound of Herlihy and
Shavit~\cite{HerlihyS99} claimed that $(2n-2)$-renaming is
impossible for every $n$.
Casta\~neda and Rajsbaum later showed that a topological lemma
underlying this and several related proofs is incorrect, and established
the exact dichotomy: $(2n-2)$-renaming is impossible when $n$ is a
prime power and is solvable otherwise
\cite{CastanedaRajsbaum2010,CastanedaRajsbaum2012}.
Their lower-bound proof uses combinatorial-topological arguments, while
their upper bound is nonconstructive and relies on a subdivision
construction.
Shortly after, Casta\~neda, Herlihy and Rajsbaum~\cite{CastanedaHR14} 
re-proved renaming impossibility when $n$ is a prime power by using the theory of \emph{equivariant} chain maps.
This resembles our approach for the more straightforward impossibility direction.

The prime-power impossibility was subsequently rederived by Attiya and
Paz~\cite{AttiyaPaz2016} using only operational and counting arguments.  
Their proof assigns signs to a restricted family
of executions and shows that a signed count of monochromatic executions
cannot vanish when $n$ is a prime power.  
Our current proof is closely related in spirit: these signed
counts are replaced by coefficients of a carried chain map, and the
same prime-power divisibility phenomenon provides the obstruction.

For the non-prime-power direction, Casta\~neda and Rajsbaum's original
existence proof was later made effective by Attiya, Casta\~neda,
Herlihy, and Paz~\cite{AttiyaCHP19}, yielding the
first explicit step-complexity bound for $(2n-2)$-renaming whenever it
is solvable.  
A similar approach was studied by Kozlov~\cite{Kozlov15}.
Our goal is different: our characterization allows 
us to prove existence without constructing the protocol directly.
Consequently, our argument does not replace~\cite{AttiyaCHP19},
which provides quantitative information absent here, but gives a
considerably shorter existential proof.

The fixed-complex representation of WSB exposes the common 
algebraic phenomenon behind both sides of the renaming dichotomy. 
For prime powers, the resulting equations rule out even a carried continuous map. 
For non-prime-powers, they yield a chain map whose geometric 
realization is a carried PL finite-to-one map; 
applying our general characterization then
yields wait-free solvability.

\section{Preliminaries}
\label{sec:preliminaries}

For a positive integer $k$, we write $[k]=\{1,\ldots,k\}$.
We consider the standard \emph{read-write shared memory} model
of distributed computing~\cite{AWbook},
and adopt a standard framework for modeling distributed computation
through algebraic topology~\cite{HerlihyKR13}.

\subsection{Read-write asynchronous shared-memory model}

We consider distributed systems with $n \geq 2$ processes,
each with a unique \emph{identifier}~($\id$).

A \emph{process} is a deterministic (infinite) state machine.
The system is \emph{asynchronous}, and all interleavings of the atomic
operations of processes are possible.
We do not limit the computational power of the processes,
the size of their private memories
or the size of the registers in the shared memory.

Processes communicate using shared memory, 
which has $n$ distinct atomic single-writer
multiple-reader \emph{registers}, one for each process. 
Each process~$i$ can store data in the shared memory
by \emph{writing} in its register; each register can be \emph{read} by any process. 
Algorithms should be \emph{wait-free}, that is, 
each process terminates within a finite number of its own steps, 
regardless of the steps of other processes.

\subsection{Elements of algebraic topology}

\begin{figure}[b]
	\centering
	\includegraphics[width=13cm]{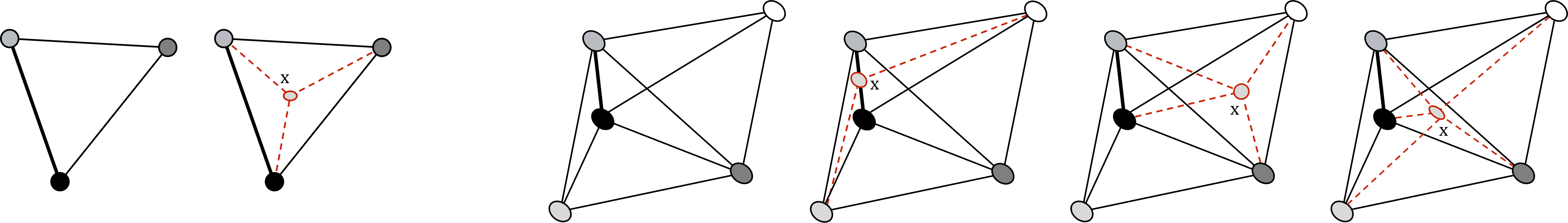}
	\caption{Left: a two-dimensional simplex and a stellar subdivision of it; right: a union of two tetrahedra with three possible stellar subdivisions.}
	\label{fig:stellar}
\end{figure}

A (simplicial) \emph{complex} is a finite collection~$\calK$ of non-empty, finite sets,
closed under inclusion, i.e., if $\sigma\in\calK$ then
for every non-empty set $\sigma'\subseteq \sigma$, $\sigma'\in\calK$.
Every set in $\calK$ is called a \emph{simplex}.
A nonempty subset of a simplex is called a \emph{face},
and a \emph{facet} of~$\calK$ is a face that is maximal
under inclusion in~$\calK$.
The \emph{dimension} of a simplex $\sigma$ 
is the cardinality of~$\sigma$ minus one; 
if the dimension of $\sigma$ is $d$,
then we sometimes say that $\sigma$ is a $d$-simplex.
For example, a vertex is a $0$-simplex, an edge is a $1$-simplex,
a triangle is a $2$-simplex and so on.
The dimension of a complex is the maximal dimension of its facets.
For example, a $2$-simplex appears on the left of Figure~\ref{fig:stellar}, 
and a complex with two tetrahedra (3-simplices) 
appears on the right of Figure~\ref{fig:stellar}.
A complex in which all facets are of the same dimension is called \emph{pure}.
The set of vertices of a complex~$\calK$ is denoted~$V(\calK)$.

Recall that $|\calK|$ denotes the geometric realization of
a simplicial complex $\calK$.
Similarly, $|v|$ denotes the  geometric realization of
a vertex $v\in V(\calK)$, which is a point in $|\calK|$.

In boundary and link expressions below, we also allow the
empty face, with $|\emptyset|=\emptyset$.
Consider two simplices $\sigma\subseteq\gamma$ in a complex $\calK$.
Recall that the \emph{link} of  $\sigma$ w.r.t.~$\gamma$ is 
\[
\lk(\sigma,\gamma)
=
\{\gamma'\subseteq\gamma\mid \gamma'\cap\sigma=\emptyset\}.
\]
The \emph{boundary} of $\sigma$ is
$\partial\sigma= \{\sigma'\subsetneqq\sigma\}$.
The (relative) \emph{interior} of a simplex $\sigma$ is $|\sigma|\setminus
\bigcup_{\substack{\emptyset\neq\tau\subsetneqq\sigma}}|\tau|$.

A complex $\calK'$ is a \emph{subdivision} of a complex $\calK$
if $|\calK'| = |\calK|$, 
and the realization of each simplex of $\calK$
is the union of the realizations of finitely many
simplices of $\calK'$.
We often write $\Div(\calK)$ for a subdivision of $\calK$.
We now define a specific type of subdivision, the \emph{stellar subdivision}.

The stellar subdivision of $\calK$ at a simplex $\sigma$ replaces $\sigma$ 
by simplices obtained by introducing a new vertex $v_\sigma$ 
in its interior and joining $v_\sigma$ to each proper face of $\sigma$. 
When $\sigma$ is contained in a simplex $\gamma$, 
the faces of $\gamma$ disjoint from $\sigma$ form the link $\lk(\sigma,\gamma)$.
Thus, the simplices replacing $\gamma$ are precisely those of the form
\[
\{v_\sigma\}\cup\sigma'\cup\gamma',
\qquad
\sigma'\subsetneqq\sigma,\quad
\gamma'\in\lk(\sigma,\gamma).
\]
This is formally defined as follows.

\begin{definition}[Stellar subdivision]
\label{def:stellar subdiv}
Let $\calK$ be a finite simplicial complex and let
$\sigma\in\calK$. 
Choose a new vertex $v_\sigma$ whose realization is a point in the interior of
$|\sigma|$, that is, 
$|v_\sigma|\in |\sigma|\setminus
\bigcup_{\sigma'\in\partial\sigma}|\sigma'|$.

The \emph{stellar subdivision of $\calK$ at $\sigma$},
denoted $\Stellar(\calK,\sigma)$, is the
simplicial complex obtained by replacing each simplex
$\gamma\in\calK$ containing $\sigma$ by the simplices
$\{v_\sigma\}\cup(\gamma\setminus\{u\})$, for all $u\in\sigma$,
and all their  faces, while leaving all simplices
$\gamma$ with $\sigma\nsubseteq\gamma$ unchanged.
We sometimes use $\Stellar(\calK,\sigma)$ to denote a pair: 
the simplicial complex and the vertex $v_\sigma$.
\end{definition}

Note that we directly subdivide $\calK$ at a \emph{simplex} $\sigma$ (as done, e.g., in~\cite{Hudson1969}).
One can also define subdividing at a \emph{point, that is, 
by specifying a point $v_\sigma$ in $\sigma$'s interior} 
and then subdividing at~$v_\sigma$~\cite{RourkeSanderson1982PL}.

In a \emph{chromatic} complex,
every vertex is a pair $v=(i,x_i)$ where $i\in [n]$ 
for some $n\geq 1$ is the \emph{color} of~$v$ 
(used to denote a process identifier),
and $x_i$ is some value (e.g., an input value or an output value).
The color of a vertex $v$ is denoted $\id(v)$; 
for clarity, we sometimes write $\id_\calK(v)$ for a vertex $v \in V(\calK)$.
Moreover, in a chromatic complex, a ``color''~$i$ appears at most once
in every simplex, that is,
a simplex is of the form $\sigma=\{(i,x_i):i\in I\}$
for some non-empty set $I\subseteq [n]$.
For such a simplex $\sigma$,
$\id(\sigma)$ is the set of colors in~$\sigma$, i.e., $\id(\sigma)=I$.

A \emph{simplicial map} from a complex $\calI$ to a complex $\calO$
is a map $\phi:V(\calI)\to V(\calO)$ preserving simplices,
i.e., for every simplex~$\sigma\in\calI$, the set $\phi(\sigma)=\{\phi(v): v\in\sigma\}$
is a simplex of~$\calO$.
A \emph{chromatic} simplicial map preserves the colors of the vertices,
i.e., for every $v \in V(\calI)$, $\id_\calI(v)= \id_\calO(\phi(v))$.

The \emph{carrier} of a point $x\in|\calK|$, denoted $\carr_\calK(x)$, is the minimal simplex $\sigma\in\calK$ such that $x\in|\sigma|$. 
As is customary in the literature, we use the same term and notation for a simplex in a subdivision:
For a subdivision $\Div(\calK)$ and a simplex $\sigma'\in\Div(\calK)$,
we denote by $\carr_\calK(\sigma')$  the minimal simplex $\sigma\in\calK$ such that $|\sigma'|\subseteq|\sigma|$~\cite[def.~2.28]{HerlihyS99} (cf.~\cite[p.~58]{HerlihyKR13}).
Note that this cannot be defined for an arbitrary set of points $S\subseteq|\calK|$, since $S$ might not be contained in $|\sigma|$ for any $\sigma\in\calK$.

Consider a complex $\calK$.
A coloring $\col$ of a subdivision $\Div(\calK)$
is \emph{Sperner} (formally, satisfies Sperner's condition) 
w.r.t.\ $\col$ and $\calK$ if the colors of each simplex $\sigma \in \Div(\calK)$ 
are contained in the original colors of $\carr(\sigma)$. 
We sometimes omit $\col$ and $\calK$ when they are clear from the context.
While Sperner's Lemma guarantees that 
if $\calK$ is properly colored then \emph{at least one} maximal simplex in $\Div(\calK)$ is properly colored by $\col$,
we want \emph{all} simplices of $\Div(\calK)$ to be properly colored.

A \emph{carrier map} from a complex $\calI$
to a complex $\calO$ is a map
$\Delta:\calI\to 2^\calO$ that maps every simplex $\sigma\in \calI$
to a sub-complex of~$\calO$;
moreover, it must be \emph{monotonic},
that is, for every $\sigma'\subseteq\sigma$,
$\Delta(\sigma')\subseteq \Delta(\sigma)$,
i.e., $\Delta(\sigma')$ is a subcomplex of $\Delta(\sigma)$.
In this work, we only consider carrier maps for which, 
for all $\sigma\in\calI$, $\Delta(\sigma)$ is \emph{pure}
and $\dim\Delta(\sigma)=\dim\sigma$.

We are only interested in chromatic complexes, 
and accordingly, all the carrier maps we consider are \emph{chromatic}, 
i.e., for every $\sigma\in\calI$,
$\Delta(\sigma)$ has the same colors as~$\sigma$.
Specifically, for a single vertex $(i,x_i)\in V(\calI)$,
all vertices in $\Delta(\{(i,x_i)\})$ have color~$i$.

Fix complexes $\calI$ and $\calO$ and a carrier map $\Delta:\calI\to 2^\calO$.
A simplicial map $\phi:\calI\to\calO$ is \emph{carried by} 
$\Delta$ if for every simplex $\sigma\in\calI$,
$\phi(\sigma)\in\Delta(\sigma)$~\cite[Def.~3.4.3(2)]{HerlihyKR13}.
For a subdivision $\Div(\calI)$ of $\calI$, a simplicial map $\phi:\Div(\calI)\to\calO$ is \emph{carried by} $\Delta$ if for every simplex $\sigma\in\Div(\calI)$,
$\phi(\sigma)\in\Delta(\carr_\calI(\sigma))$. 
A continuous map $f:|\calI|\to|\calO|$ is \emph{carried by} 
$\Delta$ if for every simplex $\sigma\in\calI$,
$f(|\sigma|)\subseteq|\Delta(\sigma)|$~\cite[page~52]{HerlihyKR13}.

A map $f:|\calI|\to|\calO|$ is \emph{piecewise-linear} (PL)~\cite[def.~1.4]{RourkeSanderson1982PL} 
if for every $x \in |\calI|$ there exists a 
\emph{conical} neighborhood $xL \subseteq |\calI|$  
such that for all $y \in L$ and all $\lambda,\mu\ge 0$ with $\lambda+\mu=1$,
$f(\lambda x + \mu y) = \lambda f(x)+\mu f(y)$.
Note that a PL map is continuous.

\subsection{Distributed Tasks as Topological Objects}

A \emph{task} for $n$ processes is a triple $(\calI,\calO,\Delta)$
where $\calI$ and $\calO$ are finite chromatic complexes of dimension at most $n-1$, with colors in $[n]$,
respectively called \emph{input} and \emph{output} complexes,
and $\Delta:\calI\to 2^{\calO}$ is an input-output specification.
We consider only \emph{chromatic tasks}, in which all complexes and 
maps are chromatic. 

Every simplex $\sigma=\{(i,x_i):i\in I\}$ of $\calI$ defines
a legal input state corresponding to the scenario in which,
for every $i\in I$, process~$i$ starts with input value~$x_i$.
Similarly, every simplex $\tau={\{(i,y_i):i\in I\}}$ of $\calO$
defines a legal output state corresponding to the scenario in which,
for every $i\in I$, process~$i$ outputs the value~$y_i$.
The map~$\Delta$ is an input-output relation specifying,
for every input state $\sigma\in\calI$, the set of output states~$\tau\in\calO$
with $\id(\tau)=\id(\sigma)$ that are legal with respect to~$\sigma$.
That is, assuming that only the processes in~$\id(\sigma)$ participate
in the computation (the set of participating processes
is not known a priori to the processes in~$\sigma$),
the processes are allowed to output any simplex $\tau\in\Delta(\sigma)$.
$\Delta(\sigma)$ can be viewed as a collection of simplices,
each with the same set of $\id$s as~$\sigma$, or,
alternatively, as the complex induced by this set of simplices and containing also all their faces.

Recall that we assume that the carrier map~$\Delta$ is \emph{monotonic},
that is, for every $\sigma,\sigma'\in\calI$, if $\sigma'\subseteq\sigma$
then $\Delta(\sigma')\subseteq\Delta(\sigma)$ as subcomplexes.
If $\Delta$ was not monotonic,
then some output vertices would have never been decided by an algorithm;
such values can be omitted from $\Delta$.

\section{The Main Theorem}
\label{sec:main theorem}

As mentioned, our first main contribution is a new characterization of task solvability, which applies to chromatic tasks of any number of processes.

\MainCharacter*

One may wonder whether the PL hypothesis can be replaced by continuity,
similarly to the $3$-process case~\cite{AttiyaFPR2025}.
That is, does a continuous, finite-to-one map $f:|\calI|\to|\calO|$ carried by $\Delta$ guarantee task solvability?
A natural approach to prove such a claim is to use the simplicial approximation theorem:
approximate a continuous finite-to-one map  $f:|\calI|\to|\calO|$ 
by a PL map $f':|\calI|\to|\calO|$ and then apply Theorem~\ref{thm:main} with $f'$.
This approach, however, cannot work in general,
since the simplicial approximation theorem does not preserve the finite-to-one property,
i.e., the PL $f'$ might not be finite-to-one.

Nevertheless, the failure of applying the simplicial approximation theorem 
does not rule out the continuous finite-to-one criterion itself.
To prove continuity is insufficient in general, we present in Appendix~\ref{sec:continuous-counterexample} a $6$-process task that admits a 
continuous, finite-to-one map as above, but not a PL finite-to-one map, and is hence unsolvable (see Theorem~\ref{thm:continuous-counterexample}).
This proves the continuity condition insufficient.

\begin{figure}[tb]
	\centering
	\includegraphics[width=11cm]{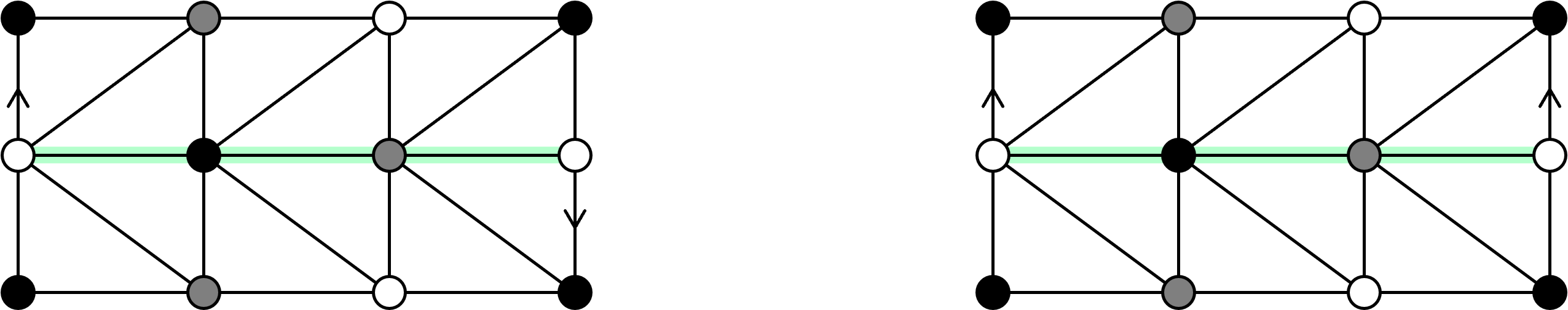}
	\caption{The M\"{o}bius Untangle Task.}
	\label{fig:mobius-intro}
\end{figure}

\paragraph{Example:}
A simple demonstration of our theorem is with the \emph{M\"{o}bius untangle} task, 
shown in Figure~\ref{fig:mobius-intro}.
The input complex $\calI$ is a chromatically triangulated M\"obius strip 
and the output complex $\calO$ is a similarly triangulated annulus, 
glued differently (see the orientation at the ends of the strips). 
The carrier map $\Delta$ specifies that a distinguished center line in $\calI$
must be mapped to the corresponding center line in $\calO$ (both shown in green).  
A natural continuous ``untwisting'' map exists, 
but it identifies infinitely many input points with a single output point 
(see later in Figure~\ref{fig:mobius-continuous}) so it is not finite-to-one.
Nevertheless, there is a $\Delta$-carried
PL map $|\calI|\to|\calO|$ that is finite-to-one, 
and our main theorem implies that the task is wait-free solvable.  
We develop this example in \cref{sec: Mobius}.

\paragraph{Proof's Roadmap:}
The next section is dedicated to proving the ``if'' direction (culminating in Lemma~\ref{lem:map implies solvability}).
That is, we assume that there exists a piecewise linear map $f : |\calI| \to |\calO|$ that is carried by $\Delta$ and is finite-to-one, and we prove the task is solvable.

In Section~\ref{sec: From PL to Simplicial}, we use a standard result of piecewise-linear topology to subdivide both the input complex $\calI$ and the output complex $\calO$ in order to ensure that the piecewise linear map $f$ is induced by a simplicial map. 
We also color the vertices of the input subdivision in a manner that will be useful later. 

In Section~\ref{sec: Subdividing and Coloring}, we further subdivide the input complex $\calI$ and assign process identifiers to vertices so as to obtain a chromatic complex. 
Ensuring a proper coloring in this step while satisfying Sperner's condition relative to the original coloring 
is rather involved.
We note that the original map $f$ must map each simplex $\sigma$ in the subdivision of $\calI$ inside a simplex of $\calO$.
Moreover, $f$ being PL and finite-to-one 
guarantees that the carrier of $f(|\sigma|)$ is a simplex 
of at least the same dimension as $\sigma$ itself. 

Throughout these transformations, the continuous map $f$
remains unchanged and hence remains carried by $\Delta$.
The coloring constructed above ensures that, 
for each vertex $v$, 
the simplex $\carr_\calO(f(|v|))$ contains
a vertex of the same color as $v$.
This is used in Section~\ref{sec: Keeping the Dimension}
when we define $\phi'(v)$ to be this vertex, 
which is unique because $\calO$ is chromatic.

Finally, in Section~\ref{sec:HS}, we apply the classical ACT, 
asserting that a chromatic simplicial map 
from a chromatic subdivision of the input complex 
to the output complex, carried by~$\Delta$, 
as we created above, implies an algorithm solving the task.

Section~\ref{sec:alg-to-map} proves the converse direction
(Lemma~\ref{lem:solvability implies map}),
showing that an algorithm solving the task yields a PL map 
that is carried by $\Delta$ and is finite-to-one.

\section{If Direction: Map Implies Algorithm}

\subsection{From PL to Simplicial}
\label{sec: From PL to Simplicial}

We are given a PL map $f : |\calI| \to |\calO|$. 
Our first step is to subdivide $\calI$ and $\calO$ so that $f$ will be induced from
a simplicial map. 
In fact, we will not require the full strength of a simplicial map; it suffices to ensure that, after subdividing $\calI$, every simplex of the subdivision is mapped into a simplex of $\calO$.

We use a standard result from PL topology.

\begin{lemma}[Simplicial Approximation for PL Maps~{\cite[Theorem~2.14]{RourkeSanderson1982PL}}]
\label{lem:pl-simplicial-approx}
Given a PL map $f : |\calI| \to |\calO|$, there exist subdivisions $\Div(\calI)$ and $\Div(\calO)$ such that $f$ is induced by a simplicial map $\phi : \Div(\calI) \to \Div(\calO)$.
\end{lemma}

\begin{figure}
	\centering
	\includegraphics[width=4.2cm]{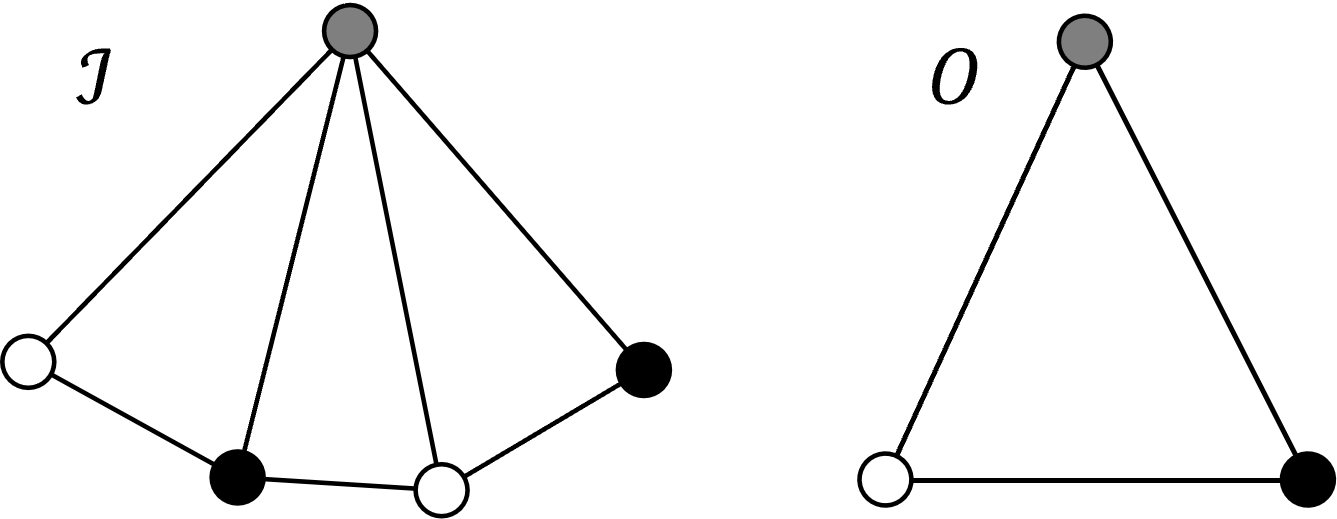} \qquad\qquad
	\includegraphics[width=4.2cm]{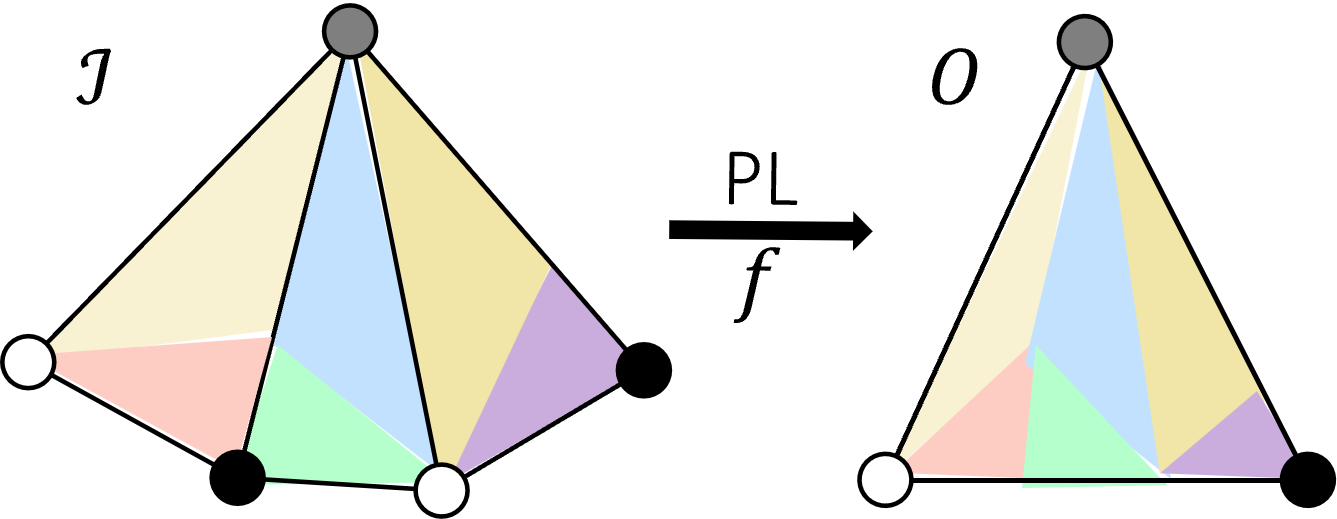} \qquad\qquad
	\includegraphics[width=4.2cm]{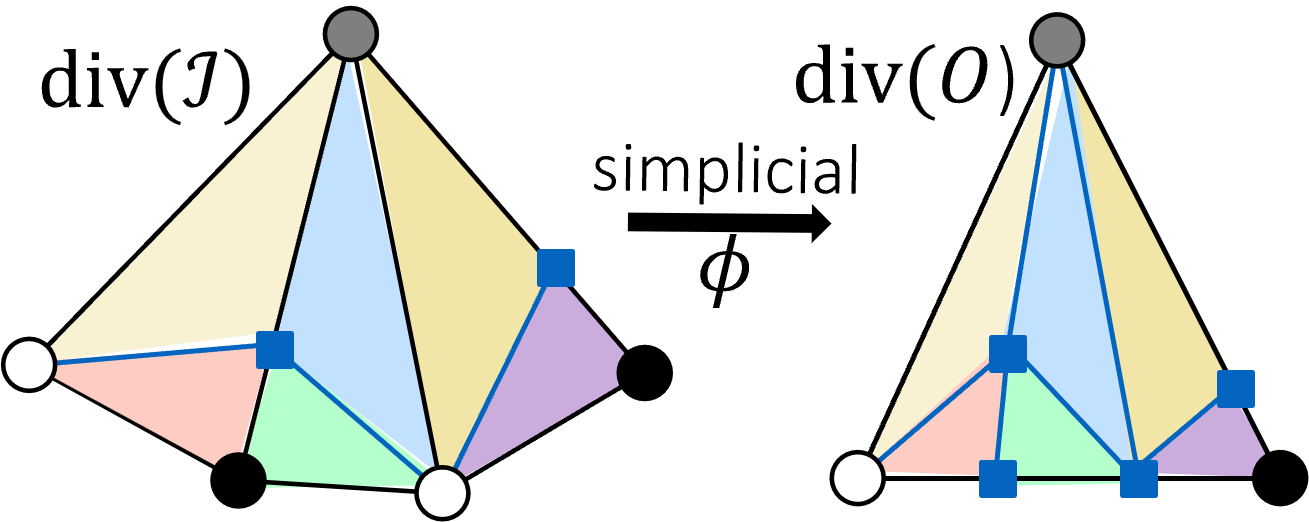}
	\caption{Making a PL map simplicial by subdivision.}
	\label{fig:PL to simplicial}
\end{figure}

At a high level, this lemma ``breaks'' the pieces of $\calI$ into simplices, which also induces a subdivision of $\calO$ into simplices (see Figure~\ref{fig:PL to simplicial}); the details, however, are much more involved. 
The important properties we get are that on each simplex of $\Div(\calI)$, $f$ is linear and its image is contained in a simplex of $\calO$ and cannot be split among several such simplices. 

\begin{lemma}
\label{lem:pl-to-carrier}
Given a PL map $f : |\calI| \to |\calO|$, there exists a subdivision $\Div(\calI)$ such that for every simplex $\sigma \in \Div(\calI)$, 
$\left.f\right|_{|\sigma|}$ is linear, and there exists a simplex $\tau_\sigma \in \calO$ 
such that $f(|\sigma|) \subseteq |\tau_\sigma|$. 
\end{lemma}

\begin{proof}
By Lemma~\ref{lem:pl-simplicial-approx}, there exist subdivisions $\Div(\calI)$ and $\Div(\calO)$ and a simplicial map $\phi : \Div(\calI) \to \Div(\calO)$ that induces $f$.

Let $\sigma \in \Div(\calI)$, then since $f$ is induced by $\phi$, it is linear on each simplex, i.e. $\left.f\right|_{|\sigma|}$ is linear.

Since $\phi(\sigma)$ is a simplex in $\Div(\calO)$, 
we can take $\tau_\sigma$ to be its carrier in $\calO$. 
By the definition of carrier, we have $|\phi(\sigma)| \subseteq |\tau_\sigma|$.
Since $\phi$ induces $f$, it follows that $f(|\sigma|) = |\phi(\sigma)|$. 
Hence, $f(|\sigma|) \subseteq |\tau_\sigma|$, as claimed.
\end{proof}

Next, 
we define a coloring $\col: V(\Div(\calI))\to[n]$ 
respecting Sperner's condition. Note that this coloring need not be proper.
Let $\id_\calI:V(\calI)\to[n]$ and $\id_\calO:V(\calO)\to[n]$ 
be the original colorings of $\calI$ and $\calO$ using process ids.

\begin{definition}\label{def:coloring div}
For $v\in V(\Div(\calI))$,  
define $\col(v)$ to be the minimal value in $\id_\calO(\carr_\calO(f(|v|))):=\{\id_\calO(u),u\in \carr_\calO(f(|v|))\}$.
\end{definition}

\begin{proposition}
\label{prop:conincide}
The coloring $\col$ coincides with the original coloring $\id_\calI$ induced by the id assignment.
\end{proposition}
\begin{proof}
For $v\in V(\calI)$, the fact that $f$ is carried by $\Delta$ gives $f(|v|)\subseteq|\Delta(v)|$.
Since $\Delta(v)$ is a set of vertices of $V(\calO)$, $f(|v|)=|w|$ for some $w\in V(\calO)$ and
$\carr(f(|v|))=\{w\}$.
The definition of $\col(v)$ gives $\col(v)=\id_\calO(w)$.
As $\Delta$ preserves the coloring we also have $\id_\calO(\Delta(v))\subseteq \id_\calI(v)$, giving $\col(v)=\id_\calO(w)=\id_\calI(v)$ and we are done.
\end{proof}

\begin{lemma}
\label{lem:c is sperner}
The coloring $\col$ of $\Div(\calI$) is Sperner w.r.t.~the coloring $\id_\calI$ of $\calI$.
\end{lemma}

\begin{proof}
Consider $v\in V(\Div(\calI))$. 
By the definition of $\col$, we have $\col(v)\in \id_\calO(\carr_\calO(f(|v|)))$. 
Since  $|v|\subseteq|\carr_\calI(v)|$, we have 
$f(|v|)\subseteq f(|\carr_\calI(v)|)$.
The fact that $f$ is carried by $\Delta$ gives $f(|v|)\subseteq f(|\carr_\calI(v)|)\subseteq|\Delta(\carr_\calI(v))|$.
Since $\Delta(\carr_\calI(v))$ is a complex, there is a minimal simplex 
$\tau\in \Delta(\carr_\calI(v))$ such that
$f(|v|)\subseteq|\tau|$.
Moreover, by the minimality of $\tau$ in $\Delta(\carr_\calI(v))\subseteq\calO$ we get $\carr_\calO(f(|v|))=\tau$, which implies 
\[\col(v)\in \id_\calO(\carr_\calO(f(|v|)))=\id_\calO(\tau)\subseteq \id_\calO(\Delta(\carr_\calI(v))).\]
As $\Delta$ preserves the coloring, we also have $\id_\calO(\Delta(\carr_\calI(v)))\subseteq \id_\calI(\carr_\calI(v))$.
Proposition~\ref{prop:conincide} implies that 
$\id_\calI(\carr_\calI(v))=\col(\carr_\calI(v))$.
This proves the lemma since
\[\col(v)\in \id_\calO(\carr_\calO(f(|v|)))=\id_\calO(\tau)\subseteq \id_\calO(\Delta(\carr_\calI(v)))\subseteq \id_\calI(\carr_\calI(v))=\col(\carr_\calI(v)) \qedhere
\]
\end{proof}

\subsection{From a Sperner Coloring to a Proper Sperner Coloring, by Subdividing}
\label{sec: Subdividing and Coloring}

We now have a subdivision $\Div(\calI)$ of $\calI$ such that the map $f:|\Div(\calI)|\to|\calO|$ is continuous, finite-to-one, and maps each $\sigma\in \Div(\calI)$ into a simplex in $\calO$. 
Moreover, $\Div(\calI)$ has a Sperner coloring $\col$, which may not be proper.
Next, we refine $\Div(\calI)$ further to get a subdivision $\Div'(\calI)$
and color the new vertices added.
We do so in order to get a coloring $\col':V(\Div'(\calI))\to [n]$ 
that agrees with $\col$ on $V(\Div(\calI))$ and is both proper and Sperner w.r.t.~$\calI$. 
Moreover, the coloring $\col'$ has the property that for each vertex $v\in\Div'(\calI)$, $\col'(v)\in \id_\calO(\carr_\calO(f(|v|)))$.

To construct $\Div'(\calI)$ from $\Div(\calI)$, we iteratively apply stellar subdivisions.
We maintain a subdivision $K$ of $\Div(\calI)$ and a coloring $\col:V(K)\to [n]$.  
Initially, $K=\Div(\calI)$ and $\col$ is the same coloring $\col$ of $\Div(\calI)$ defined up until here. 
Whenever the procedure performs a stellar subdivision, the old vertices keep their colors and only the newly added vertex receives a color;
thus, each $\col$ extends the initial coloring of $V(\Div(\calI))$. 

\subsubsection{Subcomplexes of $\Div(\calI)$ that are Preimages Under $f$} 

To refine the current subdivision $K$ and make sure it is properly colored, we group its simplices in sets that are preimages of simplices of $\calO$ under $f$.

For a subdivision $K$ and a simplex $\Sigma\in\calO$, let
\[
  \pre_f^K(\Sigma)
  =
  \{\sigma\in K : f(|\sigma|)\subseteq |\Sigma|\}.
\]
This can be thought of as the simplicial counterpart of $f^{-1}$.
When the current subdivision $K$ or the relevant map $f$ are clear from context, we sometimes omit them from the writing.

\begin{proposition}
\label{prop:properties of pre}
The mapping $\pre_f^K$ has the following properties.
\begin{enumerate}
\item \label{item:pre is complex}
For every $\Sigma\in\calO$, each set $\pre_f^K(\Sigma)$ is a subcomplex of $K$.
\item \label{item:fsigma' contained in a simplex}
For every simplex $\sigma' \in K$ there is a simplex $\Sigma_{\sigma'} \in \calO$ such that 
$f(|\sigma'|) \subseteq |\Sigma_{\sigma'}|$.
\item \label{item:union of pre covers i}
$K=\cup_{\Sigma\in\calO}\pre_f^K(\Sigma)$.
\end{enumerate}
\end{proposition}

\begin{proof}
For \eqref{item:pre is complex}, we have $\pre_f^K(\Sigma) \subseteq K$ by definition.
For the containment property, note that if $\sigma'\subseteq\sigma$ and $\sigma\in\pre_f^K(\Sigma)$ then 
by $|\sigma'|\subseteq|\sigma|$ we also have $\sigma'\in\pre_f^K(\Sigma)$.

To see \eqref{item:fsigma' contained in a simplex}, pick an arbitrary simplex $\sigma'\in K$.
Note first that $K$ is a subdivision of $\Div(\calI)$ so there is $\sigma\in \Div(\calI)$ such that $|\sigma'|\subseteq|\sigma|$.
By Lemma~\ref{lem:pl-to-carrier}, there is a simplex $\Sigma_\sigma\in\calO$ such that $|\sigma'|\subseteq|\sigma|\subseteq f^{-1}(|\Sigma_\sigma|)$.
Pick $\Sigma_{\sigma'}$ to be $\Sigma_\sigma$ .

Item~\eqref{item:union of pre covers i} is now easy:
by the above we get $\sigma'\in \pre_f^K(\Sigma_{\sigma'})$, so
$K \subseteq\cup_{\Sigma\in\calO}\pre_f^K(\Sigma)$.
The containment in the other direction is due to the definition of $\pre_f$.
\end{proof}

The next lemma follows from classical results regarding finite-to-one maps 
(see, e.g.,~Hurewicz-Wallman~\cite[Ch.~VII]{HurewiczWallman1948} 
or Engelking~\cite{Engelking1978}).
For completeness, we prove it here using elementary tools,
for our restricted setting. 

\begin{restatable}{lemma}{dimPre}
\label{lem: dim of pre}
    For any $\Sigma\in \calO$ and subdivision $K$ of $\Div(\calI)$, any $\sigma\in\pre_f^K(\Sigma)$ satisfies $\dim(\sigma)\leq\dim(\Sigma)$.
\end{restatable}

\begin{proof}
Assume otherwise, that there are $\sigma\in K$ and $\Sigma\in\calO$ with $\dim(\sigma)>\dim(\Sigma)$
such that $f(|\sigma|)\subseteq|\Sigma|$.

Let $\dim(\sigma)=d$ and write $\sigma = \{v_0,\dots,v_d\}$. 
Since $\Sigma$ has at most $d$ vertices, the points $\{f(|v_i|)\mid v_i\in\sigma\}$ are \emph{affinely dependent}, i.e., 
there exist real numbers $\lambda_0,\dots,\lambda_d$, not all zero, such that
\[
\sum_{i=0}^d \lambda_i = 0
\quad\text{and}\quad
\sum_{i=0}^d \lambda_i f(|v_i|) = 0.
\]

Let $x=\sum_{i=0}^d a_i |v_i|$ be a point in the interior of $|\sigma|$ written in barycentric coordinates, i.e. $a_i>0$ for all $i$, and $\sum a_i=1$. 
Consider slight perturbations of $x$: for $t\in \mathbb{R}$, define
\[
x_t = \sum_{i=0}^d (a_i + t\lambda_i)|v_i|
\]
and note that $\sum (a_i + t\lambda_i)=1$ for all $t$. 
Since $\lambda_i$ are not all $0$, and $a_i>0$ for all $i$, there is $\epsilon>0$ such that for all $t\in[-\epsilon,\epsilon]$ and for all $i$ we have $a_i + t\lambda_i \ge 0$, hence $x_t\in |\sigma|$.

For such $t$, we note that
\[
f(x_t)
= \sum_{i=0}^d (a_i + t\lambda_i) f(|v_i|)
= \sum_{i=0}^d a_i f(|v_i|) + t \sum_{i=0}^d \lambda_i f(|v_i|)
= f(x)
\]
where the first equality uses the linearity of $\left.f\right|_\sigma$ (Lemma~\ref{lem:pl-to-carrier}).

Thus $f^{-1}(f(x))$ contains infinitely many points $x_t$, in contradiction to $f$ being finite-to-one. 
\end{proof}

\subsubsection{Pushing down violated edges and shattering shallow simplices}

We start with two concepts that are key in our construction.

\begin{definition}[violated edge]
An edge $e=\{v,v'\}\in K$ is \emph{violated} if $\col(v)=\col(v')$; we sometimes say that the edge is \emph{$\col(v)$-violated}.
\end{definition}

For $d\in\{0,\ldots,n-1\}$ and a $d$-simplex $\Sigma\in\calO$, write the colors of $\Sigma$ as $c_0<\cdots<c_d$.

\begin{definition}[shallow simplex]
A simplex $\sigma\in \pre_f^K(\Sigma)$ is \emph{shallow} (w.r.t.~$\col$) 
if all its colors are below $c_{\dim(\sigma)}$, i.e.,
$\col(v) < c_{\dim(\sigma)}$ for every vertex $v\in \sigma$.
\end{definition}

When all vertices of $\pre_f^K(\Sigma)$ are colored by colors of
$\Sigma$, a shallow simplex is not properly colored.
The notion of a shallow simplex might be counterintuitive at first, as it relates the \emph{colors} of the vertices in $\sigma$ and the \emph{dimension} of $\sigma$, but the following claim shows why it is nevertheless useful.

\begin{claim}
\label{claim:proper iff not shallow}
Suppose $\Sigma\in \calO$ has colors $c_0<\cdots<c_d$, and that for every vertex $v \in \pre_f^K(\Sigma)$, $\col(v) \in \{c_0,\ldots,c_d\}$.
Assume the only violations of the coloring in $\pre_f^K(\Sigma)$ are edges colored $(c_0,c_0)$.
Then, a simplex $\sigma\in \pre_f^K(\Sigma)$ is properly colored if and only if no face $\sigma'\subseteq\sigma$ is shallow.
\end{claim}

\begin{proof}
    Assume first that $\sigma$ is properly colored, and take any $\sigma'\subseteq\sigma$, which must also be properly colored. 
    Thus, $\col (v) \neq \col (v')$ for all $v\neq v'$ in $\sigma'$, so at least $\dim(\sigma')+1$ different colors from $c_0,\ldots,c_d$ are used in $\sigma'$ (these colors suffice thanks to Lemma~\ref{lem: dim of pre}).
    Hence, the largest color appearing in $\sigma'$ is at least
    $c_{\dim(\sigma')}$, and $\sigma'$ is not shallow.

    For the opposite direction, assume $\sigma$ is not properly colored.
    Since there are only $c_0$-violated edges, there must be such an edge:
    $e=\{v,v'\}\subseteq\sigma$ with $\col(v)=\col(v')=c_0$.
    But $\dim(\{v,v'\})=1$, and we found a shallow simplex $e\subseteq\sigma$.
\end{proof}

\paragraph{The refinement procedure.}
We handle simplices of $\calO$ in increasing dimension, 
and refine the ``preimage'' of each separately.
Let $\Sigma_1,\ldots,\Sigma_m$ be the simplices of $\calO$ in a non-decreasing order of dimension.
For a $d$-simplex $\Sigma_t\in\calO$
with colors $c_0<\cdots<c_d$ 
the procedure first ``pushes'' the colors of all violated edges in
$\pre_f^K(\Sigma_t)$ down to color $c_0$, 
and then eliminates shallow simplices in decreasing order of dimension $d'=d,d-1,\ldots,1$.

The procedure goes as follows.
\begin{description}
\item[let $\Sigma_1,\ldots,\Sigma_m$ be the simplices of $\calO$ in a non-decreasing order of dimension]
\item[for each $\Sigma_t\in\calO$, $t=1,\ldots,m$:]
Let $d$ be the dimension of $\Sigma_t$, and $c_0<\cdots<c_d$ its colors
    \begin{description}
    \item[while there is a violated edge $e=\{v,v'\}\in\pre_f^K(\Sigma_t)$ with $\col(v)=\col(v')\neq c_0$:]
                 (Push down violated edges)\\
        $(K,v_e) \gets \Stellar(K,e)$\\
        $\col(v_e)\gets c_0$
    \item[for $d'=d,d-1,\ldots,1$:]~    
      \begin{description}
      \item[while there is a shallow $d'$-simplex
      $\sigma\in\pre_f^K(\Sigma_t)$:] (Shatter shallow simplices)~\\ 
        $(K,v_\sigma) \gets \Stellar(K,\sigma)$\\
        $\col(v_\sigma)\gets c_{d'}$
      \end{description}
    \end{description}
    \item[output:] $\Div'(\calI)\gets K,\col'\gets\col$
\end{description}
We next describe the two inner steps in detail.

\paragraph{Pushing down violated edges.}
As long as $\pre_f^K(\Sigma)$ contains a violated edge
$e=\{v,v'\}$ with $\col(v)=\col(v')\ne c_0$, 
stellar subdivide $K$ at $e$:
add a vertex $v_e$ in the interior of $e$, 
color it $\col(v_e)=c_0$, and replace $K$ by the stellar
subdivision of $K$ at $e$ (recall Definition~\ref{def:stellar subdiv}).   
This removes the violated edge $e$ from $\pre_f^K(\Sigma)$.  
Any newly created violated edge has a vertex colored
$c_0$, and hence the number of violated edges in $\pre_f^K(\Sigma)$
whose colors are not $c_0$ strictly decreases.
Since the initial complex $\pre_f^K(\Sigma)$ is finite, 
and no new violated edges with color different than $c_0$ are added, 
this loop terminates.

\paragraph{Shattering shallow simplices.}
After pushing down all violated edges, 
we only have $c_0$-violated edges in $\pre_f^K(\Sigma)$, if any.
For every $d'=d,d-1,\ldots,1$, 
if there is a shallow $d'$-simplex $\sigma$ in $\pre_f^K(\Sigma)$
then stellar subdivide $K$ at $\sigma$ by adding a new vertex $v_\sigma$
and set $\col(v_\sigma)=c_{d'}$.

\begin{figure}
	\centering
    \includegraphics[scale=.55]{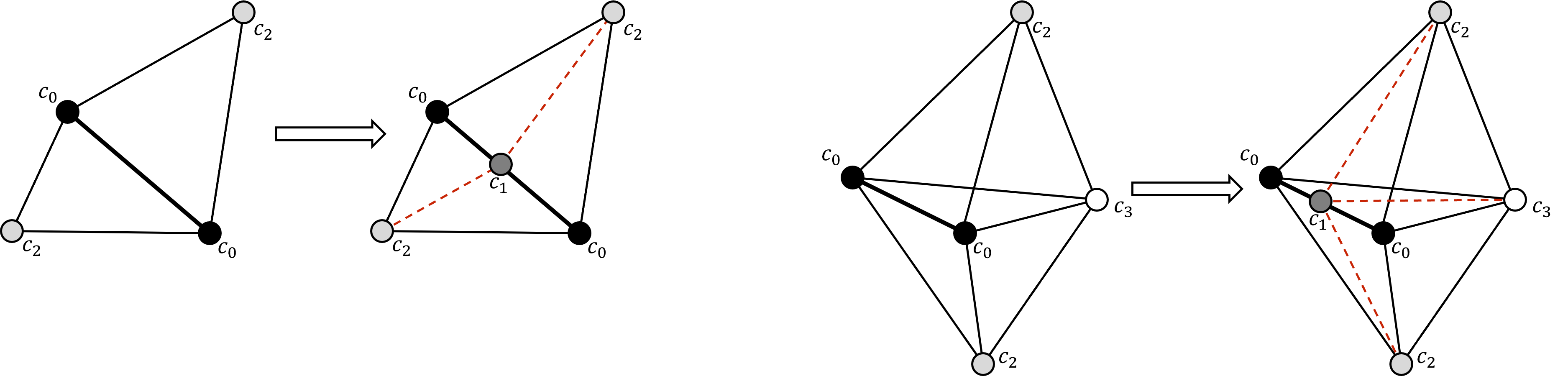}
    \caption{Eliminating shallow edges ($d'=1$) by stellar subdivision, 
    for $d=2$ (left) and $d=3$ (right).}
	\label{fig:base shallow}
\end{figure}

\begin{figure}
	\centering
    \includegraphics[scale=.60]{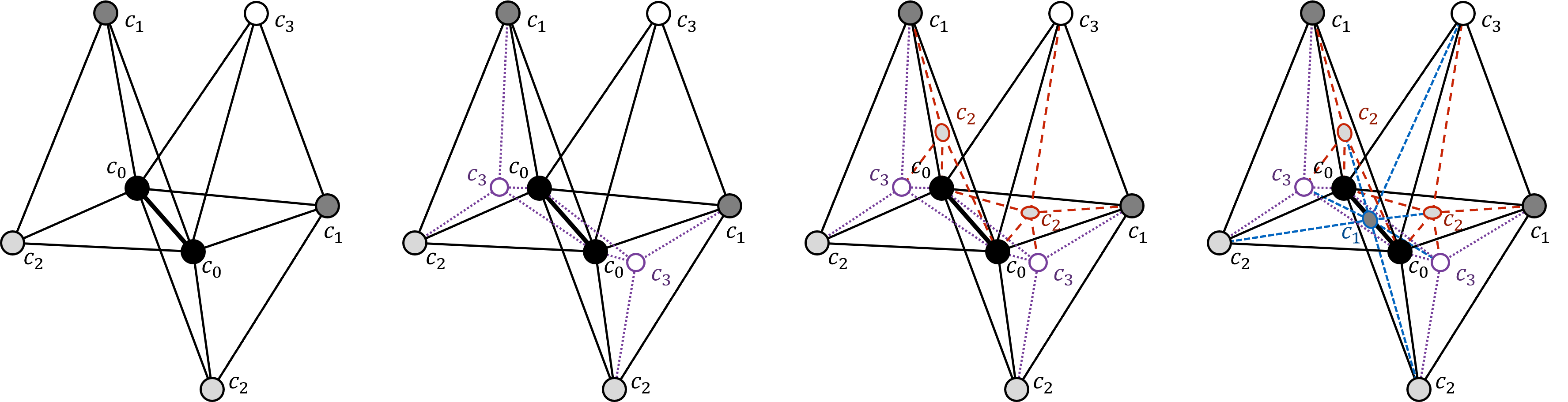}
    \par \hfill(1)\hfill\hfill(2)\hfill\hfill(3)\hfill\hfill(4)\hspace{15mm}
   \caption{
    Eliminating shallow simplices. 
    (1)~Part of $\pre_f(\Sigma)$ with a shallow edge (black, marked $(c_0,c_0)$).
    The triangles containing the edge block us from directly subdividing it using any of the colors.
    Instead, we eliminate shallow simplices top-down.
    (2)~Subdivide tetrahedra using $c_3$ (in purple) to ensure the relevant (shallow) triangles are not shared by tetrahedra with color $c_2$.
    (3)~Subdivide triangles using $c_2$ (in red) to ensure the violated edge is not shared by triangles with color $c_1$.
    (4)~Subdivide the shallow edge using $c_1$ (in blue) to eliminate it.}
	\label{fig:eliminating}
\end{figure}

For example, in the last sub-phase, $d'=1$,
we handle shallow \emph{edges}; 
note that these are exactly the $c_0$-violated edges. 
We perform a stellar subdivision at the edge, by adding a vertex colored $c_1$.
The prior sub-phases guarantee that this edge is not a part of triangle colored $(c_0,c_0,c_1)$ (as this is a shallow $2$-simplex that would have been handled when $d'=2$), so no violated edge is created.
Figure~\ref{fig:base shallow} shows two simple examples of shallow edges, before and after the stellar subdivision, 
in dimension 2 (the pair on the left) and dimension 3 (the pair on the right).
Figure~\ref{fig:eliminating} shows a more involved example for dimension~3.

We now show that the two inner loops terminate and why, after handling $\Sigma$, no violated edge remains in $\pre^K_f(\Sigma)$.
The next proposition generalizes the argument from $d'=1$ to any dimension.
It uses the fact that the new simplices are not contained in shallow simplices, to show that no violated edges are created.
For brevity, we sometimes use $K^+$ as a shorthand for $\Stellar(K,\sigma)$ 
in the proofs of the coming propositions.

\begin{proposition}
\label{prop: not creating violated edges in pref sigma}
Assume that $\pre_f^K(\Sigma)$ contains no
shallow simplices of dimension larger than $d'$.  
When a shallow $d'$-simplex $\sigma\in \pre_f^K(\Sigma)$ is shattered, 
no new violated edges are created in $\pre_f^{K}(\Sigma)$.
\end{proposition}

\begin{proof}
All the new edges of $K^+=\Stellar(K,\sigma)$ are of the form $\{v,v_\sigma\}$, 
where $v$ is a vertex of a simplex of $K$ containing $\sigma$.  
Suppose there is a violated edge $\{v,v_\sigma\}$  in $\pre_f^{K^+}(\Sigma)$, then $\col(v)=\col(v_\sigma)=c_{d'}$.

If $v \in \sigma$ then $\col(v)=c_{d'}$ contradicts the fact that $\sigma$ is shallow.
Therefore, $v \notin \sigma$, and $\sigma\cup\{v\}$ is a simplex of $K$ contained in $\pre_f^K(\Sigma)$.  
If $d'=d$, then $\sigma\cup\{v\}\in\pre_f^K(\Sigma)$ has
dimension $d+1>\dim(\Sigma)$, 
contradicting \cref{lem: dim of pre}.
If $d'<d$, all its vertex colors are at most $c_{d'}<c_{d'+1}$,
so $\sigma\cup\{v\}$ is a shallow $(d'+1)$-simplex,
contradicting the assumption that 
$\pre_f^K(\Sigma)$ has no shallow simplices of dimension larger than~$d'$.
\end{proof}

Similarly, we show that no shallow simplices are created.

\begin{lemma}
\label{lem: not creating shallow simplices in pref sigma}
Assume that $\pre_f^K(\Sigma)$ contains no
shallow simplices of dimension larger than $d'$.  
When a shallow $d'$-simplex
$\sigma\in\pre_f^K(\Sigma)$ is shattered, no new shallow simplices are created in $\pre_f^{K}(\Sigma)$.
\end{lemma}

\begin{figure}
    \centering
    \includegraphics[width=.7\textwidth]{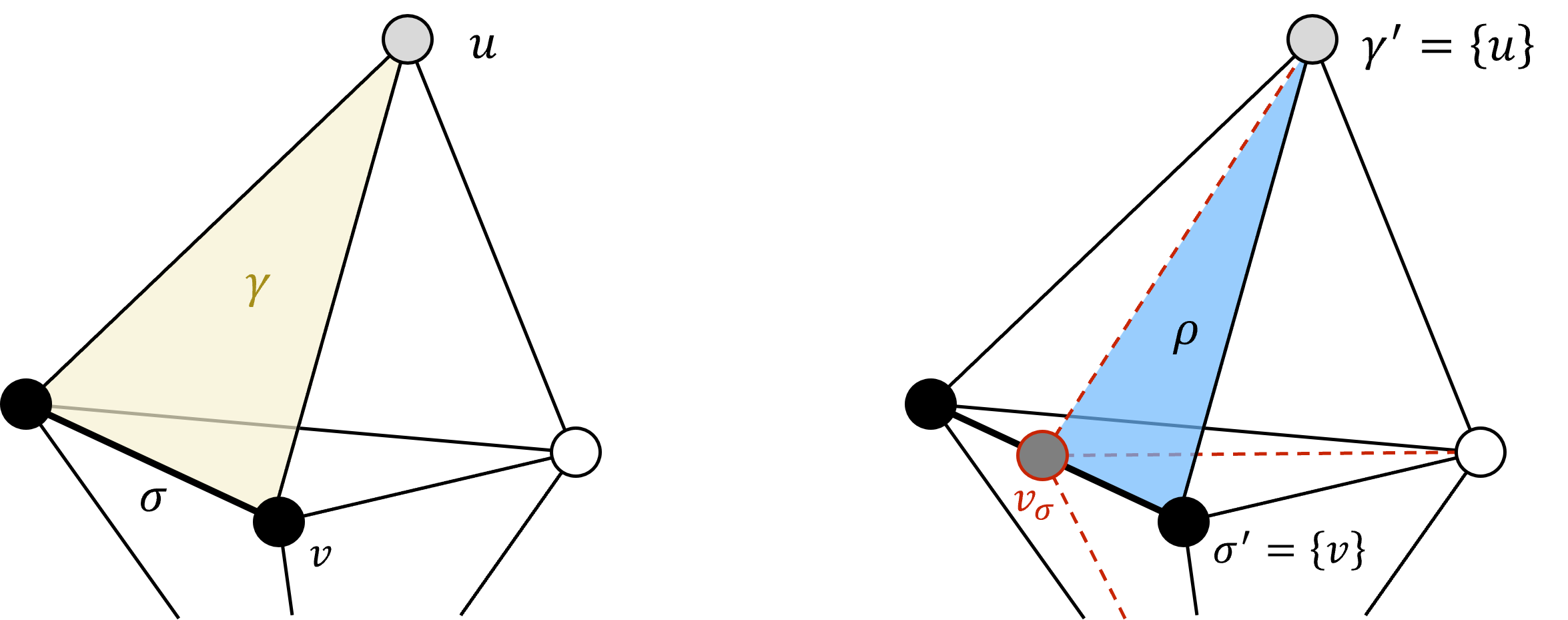}
    \caption{Illustrations for the proof of \cref{lem: not creating shallow simplices in pref sigma}.}
    \label{fig:shallow}
\end{figure}

\begin{proof}
Every newly created simplex $\rho$ in $K^+:=\Stellar(K,\sigma)$
contains $v_\sigma$, whose color is $c_{d'}$.
If $\dim(\rho)\leq d'$ then $c_{\dim\rho}\leq c_{d'}$, 
so $\rho$ is not shallow.

Now consider a newly created simplex $\rho\in\pre_f^{K^+}(\Sigma)$ with $\dim(\rho)>d'$.  
Then $\rho=\{v_\sigma\}\cup\sigma'\cup\gamma'$ (all disjoint), where 
$\sigma'\subsetneqq\sigma$ and $
\gamma'\in\lk(\sigma,\gamma)$ for a simplex $\gamma\in K$ satisfying $\sigma\subseteq\gamma$.
Note that there might be several different simplices $\gamma\in K$ yielding the same $\gamma'$ and $\rho$.
Fix the minimal one, i.e., $\gamma=\sigma\cup\gamma'$;
note that $\sigma\cap\gamma'=\emptyset$.
(See an example in dimension 3 in Figure~\ref{fig:shallow}.)

By $\sigma\in\pre_f^K(\Sigma)$, we have
$f(|\sigma|)\subseteq|\Sigma|$.
By $\gamma'\subseteq\rho$ and $\rho\in\pre_f^{K^+}(\Sigma)$
we have $f(|\gamma'|)\subseteq|\Sigma|$.
Finally, $\gamma$ is a simplex in the subdivision $K$ of $\Div(\calI)$, so by Lemma~\ref{lem:pl-to-carrier}, $f$ is linear on $|\gamma|$.
We have $\gamma=\sigma\cup\gamma'$, so every point in $|\gamma|$ is a linear combination of points in $|\sigma|$ and $|\gamma'|$.
The linearity of $f$ then implies that $f(|\gamma|)\subseteq|\Sigma|$, 
i.e. $\gamma\in\pre_f^K(\Sigma)$.

Since $\dim\gamma\geq\dim\rho>d'$, the hypothesis implies
that $\gamma$ is not shallow.
Hence, there is a vertex $u\in\gamma$ with $c_{\dim(\gamma)} \leq \col(u)$.
As $\sigma\subseteq\gamma$, we get
$c_{\dim(\sigma)} \leq c_{\dim(\gamma)} \leq \col(u)$.
But we subdivided $\sigma$ since it was shallow, so $u\notin\sigma$.
As $u\in\gamma=\sigma\cup\gamma'$,
we get $u\in\gamma'$.

Finally, we reexamine $\rho=\{v_\sigma\}\cup\sigma'\cup\gamma'$.
By $\sigma'\subsetneqq\sigma$, we get 
$\dim(\rho)
=|\sigma'|+|\gamma'|
\leq (|\sigma|-1)+|\gamma'| = \dim(\gamma)$, 
since $\gamma=\sigma\cup\gamma'$.
We already established that $u\in\gamma'\subseteq\rho$ and $c_{\dim(\gamma)} \leq \col(u)$, which completes the proof:
$c_{\dim(\rho)} \leq c_{\dim(\gamma)} \leq \col(u)$, 
and $\rho$ is not shallow.
\end{proof}

Since $K$ is finite before handling simplices of dimension $d'$ and \cref{lem: not creating shallow simplices in pref sigma} shows that shattering a shallow $d'$-simplex does not create new shallow simplices in $\pre_f^K(\Sigma)$, the while-loop for this value of $d'$ terminates.

\begin{lemma}\label{lem:inductive invariants}
Let $\Sigma_1,\ldots,\Sigma_m$ be the simplices of $\calO$ in the order in which they are handled, and let $K_t$ be the subdivision of $\calI$ after handling $\Sigma_t$.  
For every $t$, $1 \leq t \leq m$ and every $s$, $1 \leq s\leq t$, the following hold.
\begin{enumerate}
\item \label{item:unchanged}
$\pre_f^{K_t}(\Sigma_s)=\pre_f^{K_s}(\Sigma_s)$; 
that is, the subcomplex $\pre_f^{K_s}(\Sigma_s)$ remains unchanged between handling $\Sigma_s$ and until after handling $\Sigma_t$.
The equality also holds for its coloring.

\item \label{item:carried}
For every vertex $v\in\pre_f^{K_t}(\Sigma_t)$ created while handling $\Sigma_s$, $\carr_{\calO}(f(|v|))=\Sigma_s$.

\item \label{item:proper color}
The subcomplex $\pre_f^{K_t}(\Sigma_t)$ is properly colored.
\end{enumerate}
\end{lemma}

\begin{proof}
We prove the statements simultaneously by induction on $t$.  
Consider the $d$-simplex $\Sigma_t$, write its colors as $c_0<\cdots<c_d$, and assume the lemma holds for all $t_0 < t$.

We first prove (\ref{item:unchanged}); 
the claim is trivial for $s=t$, so we only study the $s<t$ case (see the left-hand side of Figure~\ref{fig:inductive-all}).
Assume towards a contradiction that, while handling some $\Sigma_{t'}$ with $s<t'\le t$, the procedure subdivides a simplex $\sigma\in \pre_f^{K_s}(\Sigma_s)$. Since $\sigma$ is selected while handling $\Sigma_{t'}$, we also have $f(|\sigma|)\subseteq |\Sigma_{t'}|$. Hence $f(|\sigma|)\subseteq |\Sigma_s\cap\Sigma_{t'}|$.
Denote $\Sigma_{s'}=\Sigma_s\cap\Sigma_{t'}$, 
so $f(|\sigma|)\subseteq|\Sigma_{s'}|$, and moreover,
$\Sigma_{s'}\subseteq\Sigma_{s}$, which implies $s'\leq s<t'$.
Since $\calO$ is a simplicial complex, $\Sigma_{s'}$ is also a simplex of $\calO$, and moreover,
$\dim(\Sigma_{s'})<\dim(\Sigma_{t'})$.
By $\sigma\in K_s$, we get $\sigma\in \pre_f^{K_{s}}(\Sigma_{s'})$,
which also implies 
$\sigma\in \pre_f^{K_{s'}}(\Sigma_{s'})$:
this is trivial for $s'=s$, and a conclusion of the induction hypothesis on~(\ref{item:unchanged}) for $s' < s$.
Next, $\Sigma_{s'}$ was handled by the algorithm before $\Sigma_{t'}$, so the induction hypothesis on (\ref{item:proper color}) gives that $\sigma$ is properly colored after handling $\Sigma_{s'}$, and by the induction hypothesis on (\ref{item:unchanged}), for $t'-1<t$ , it is still properly colored before handling $\Sigma_{t'}$.
But only violated edges or shallow simplices (which are not properly colored) are subdivided by the algorithm when handling $\Sigma_{t'}$, a
contradiction. 

For (\ref{item:carried}), the case $s<t$ is now easy. 
The claim holds for $v\in\pre_f^{K_s}(\Sigma_s)$ that was created while handling $\Sigma_s$ by the induction hypothesis for (\ref{item:carried}).
It persists up to and including $t$, by (\ref{item:unchanged}), which we just proved.

\begin{figure}
    \centering
\includegraphics[width=0.9\linewidth]{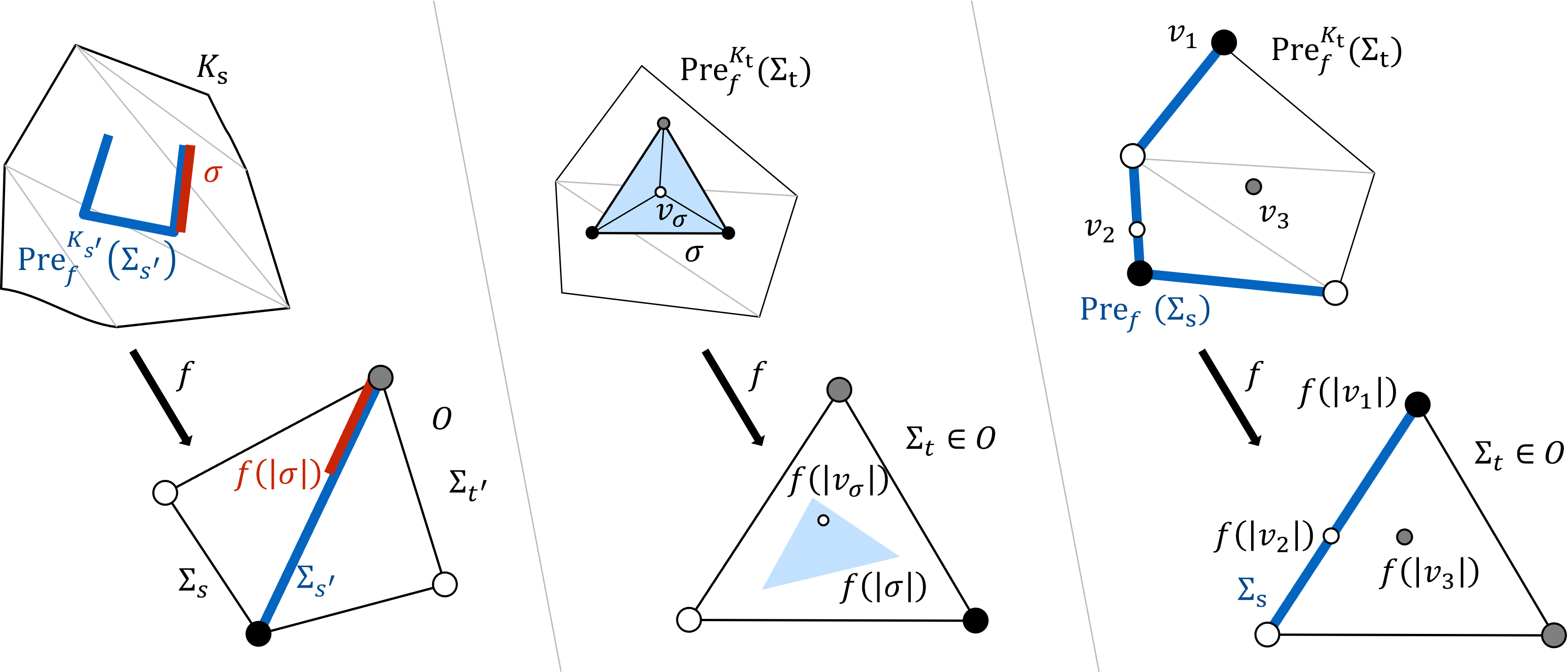} 
    \caption{Illustrations for the proof of Lemma~\ref{lem:inductive invariants}}
    \label{fig:inductive-all}
\end{figure}

We now prove (2) with $s=t$, that is, for vertices created in the current phase; see the center of  Figure~\ref{fig:inductive-all}.
Let $v_\sigma$ be the vertex introduced when pushing down or shattering a simplex $\sigma$. 
The images of the vertices of $\sigma$ are not all contained in any proper face $\Sigma'\subsetneqq\Sigma_t$: otherwise, by linearity of $f$ on $\sigma$, we would have $\sigma\in\pre_f^K(\Sigma')$. 
Since $\Sigma'$ was handled before $\Sigma_t$, (\ref{item:unchanged}) and~(\ref{item:proper color}) imply that $\sigma$ is already properly colored, so it could not be selected for subdivision while handling $\Sigma_t$.
Since $|v_\sigma|$ is in $\interior|\sigma|$ and $f$ is linear on $\sigma$, $f(|v_\sigma|)$ is a positive convex combination of the images of all vertices of $\sigma$. 
As these images are not jointly contained in any proper face of $\Sigma_t$, 
their supports contain every vertex of $\Sigma_t$.
Therefore, $f(|v_\sigma|)$ has positive barycentric coefficient at every vertex of $\Sigma_t$, and $\carr_{\calO}(f(|v_\sigma|))=\Sigma_t$.

Finally, to see (\ref{item:proper color}),
we only need to prove proper coloring for the current $\Sigma_t$. 
Before proving that, we claim that every vertex of $\pre_f^{K_t}(\Sigma_t)$ is colored by a color of $\Sigma_t$;
see the right-hand side of Figure~\ref{fig:inductive-all}.
This is true for the vertices of $\Div(\calI)$ by Definition~\ref{def:coloring div}.
It also holds for vertices that were created before handling $\Sigma_t$:
if $v\in\pre_f^{K_t}(\Sigma_t)$ was created while handling $\Sigma_s$ for $s<t$ then by the induction hypothesis
for~(\ref{item:carried}) we get $\carr_{\calO}(f(|v|))=\Sigma_s$,
and $f(|v|)\in|\Sigma_t|$ then gives $\Sigma_s\subseteq \Sigma_t$.
When executing the algorithm for $\Sigma_s$, $v$ is assigned a color of a vertex of $\Sigma_s$, and this vertex also belongs to $\Sigma_t$ 
since $\Sigma_s\subseteq \Sigma_t$.
As the procedure does not change assigned colors, this color persists.
Lastly, it holds for vertices of $\pre_f^{K_t}(\Sigma_t)$ that are created while handling $\Sigma_t$, as these are assigned a color from $\Sigma_t$ by the procedure.

We can now prove that $\pre_f^{K_t}(\Sigma_t)$ is properly colored. 
Recall that $d=\dim(\Sigma_t)$.
If $d=0$, Lemma~\ref{lem: dim of pre} implies that $\pre_f^{K_t}(\Sigma_t)$ is a set of vertices and is therefore properly colored.  
For $d > 0$, note that we established that (\ref{item:carried}) holds up to handling $\Sigma_t$ and including, 
so $\pre_f^{K_t}(\Sigma_t)$ is colored with the colors of $\Sigma_t$.
After the procedure finishes pushing down edges, only $c_0$-violated edges remain.  
By Proposition~\ref{prop: not creating violated edges in pref sigma} and \cref{lem: not creating shallow simplices in pref sigma}, shattering shallow simplices 
does not create new violated edges or shallow simplices in $\pre_f(\Sigma_t)$, and the while loop that goes over all simplices guarantees that no shallow simplices are left.
Therefore, by Claim~\ref{claim:proper iff not shallow}, $\pre_f^{K_t}(\Sigma_t)$ is properly colored, proving (\ref{item:proper color}). 
\end{proof}

This allows to prove that $\col'$ is Sperner.

\begin{lemma}
\label{lem:c' is sperner}
The final coloring $\col'$ of $\Div'(\calI$) is Sperner w.r.t.~the coloring $\id_\calI$ of $\calI$.
\end{lemma}

\begin{proof}
We consider the vertices of $\Div'(\calI$) by the phase in which they were created; recall that our procedure never changes a color assigned to a vertex.
A vertex $v\in V(\Div(\calI))$ is colored $\col'(v)=\col(v) \in \col(\carr_\calI(v))$ by Lemma~\ref{lem:c is sperner}, and $\col(\carr_\calI(v))=\id_\calI(\carr_\calI(v))$ by Proposition~\ref{prop:conincide}.

For $v \in V(\Div'(\calI))\setminus V(\Div(\calI))$,
\cref{lem:inductive invariants}(\ref{item:carried}) guarantees that $v$ was created (and colored) while handling $\carr_\calO(f(|v|))$.
The subdivision procedure assigns such a vertex a color from the colors $\{c_0,\ldots,c_d\}=\id_\calO(\carr_\calO(f(|v|)))$, which remained unchanged until defining $\Div'$ and $\col'$ by \cref{lem:inductive invariants}(\ref{item:unchanged}).
The rest of the proof is similar to the proof of Lemma~\ref{lem:c is sperner}, as follows.

Since $|v|\subseteq|\carr_\calI(v)|$, we have 
$f(|v|)\subseteq f(|\carr_\calI(v)|)$.
The fact that $f$ is carried by $\Delta$ gives $f(|v|)\subseteq f(|\carr_\calI(v)|)\subseteq|\Delta(\carr_\calI(v))|$.
Since $\Delta(\carr_\calI(v))$ is a complex, there is a minimal simplex 
$\tau\in \Delta(\carr_\calI(v))$ such that
$f(|v|)\subseteq|\tau|$.
Moreover, by the minimality of $\tau$ in $\Delta(\carr_\calI(v))\subseteq\calO$ we get $\carr_\calO(f(|v|))=\tau$, which implies 
\[\col'(v)\in \id_\calO(\carr_\calO(f(|v|)))=\id_\calO(\tau)\subseteq \id_\calO(\Delta(\carr_\calI(v))).\]
As $\Delta$ preserves the coloring, we also have $\id_\calO(\Delta(\carr_\calI(v)))\subseteq \id_\calI(\carr_\calI(v))$.
This boils down to 
\[\col'(v)\in \id_\calO(\carr_\calO(f(|v|)))=\id_\calO(\tau)\subseteq \id_\calO(\Delta(\carr_\calI(v)))\subseteq \id_\calI(\carr_\calI(v))\]
and we are done.
\end{proof}

\begin{lemma}
\label{lem:sd' and coloring}
There is a subdivision $\Div'(I)$ of $\Div(\calI)$, and a coloring 
$\col':V(\Div'(\calI))\to [n]$ that agrees with $\col$ on $V(\Div(\calI))$ 
and is both proper and Sperner w.r.t.~$\calI$.
Moreover, for every vertex $v\in\Div'(\calI)$, 
$\col'(v)\in \id_\calO(\carr_\calO(f(|v|)))$.
\end{lemma}

\begin{proof}
The construction never recolors vertices, 
so $\col'$ agrees with $\col$ on $V(\Div(\calI))$.  
By Lemma~\ref{lem:c' is sperner}, $\col'$ is Sperner. 

We argue that $\col'$ is proper.
For any simplex $\rho \in \Div'(\calI)$, 
there is a simplex $\Sigma\in \calO$ such that $\rho \in\pre_f(\Sigma)$ 
(by Proposition~\ref{prop:properties of pre}(3)). 
Once $\Sigma$ is handled, $\rho$ is properly colored by \cref{lem:inductive invariants}(\ref{item:proper color}), 
and does not change by \cref{lem:inductive invariants}(\ref{item:unchanged}).

Finally, the carrier-color condition holds for vertices of $\Div(\calI)$ by Definition~\ref{def:coloring div}.
For vertices in $V(\Div'(\calI))\setminus V(\Div(\calI))$ 
created while handling some $\Sigma_t$, 
the condition holds since by \cref{lem:inductive invariants}(\ref{item:carried}), $\carr_O(f(|v|))=\Sigma_t$
and the algorithm assigns $v$ one of the colors of $\Sigma_t$.
\end{proof}

\subsection{Defining a Simplicial Map}
\label{sec: Keeping the Dimension}

We finally have all the tools to define a color-preserving map from the input to the output.

Assume $f$ is a PL map as above, and consider $\Div(\calI)$ and $\Div'(\calI)$.

\begin{definition}[A color-preserving simplicial map]
\label{def: the simplicial map}
Define $\phi':\Div'(\calI)\to\calO$ by mapping each vertex $v \in V(\Div'(\calI))$ 
to the unique vertex in $V(\carr_\calO(f(|v|)))$ satisfying $\col'(v) = \id_\calO(\phi'(v))$.
\end{definition}

\begin{lemma}
\label{lem:color-preserving-map}
The map $\phi' : \Div'(\calI) \to \calO$ 
is a well-defined, simplicial and color-preserving map.
\end{lemma}

\begin{proof}
Recall that by Definition~\ref{def:coloring div}, for $v\in V(\Div(\calI))$, 
$\col'(v)=\col(v)$ is the minimal value in
$\id_\calO(\carr_\calO(f(|v|)))$.

To see that $\phi'(v)$ is well defined, first note that there exists 
at most one vertex $w$ in $\carr(f(|v|))$ such that $\col'(v) = \id_\calO(w)$, 
since $\carr(f(|v|))$ is a simplex in $\calO$ and $\id_\calO$ is a proper coloring of $\calO$.

Such a vertex always exists due to the choice of $\col'(v)$. 
Every $v\in\Div(\calI)$ was colored (Section~\ref{sec: From PL to Simplicial}) 
with a color of a vertex in $\carr_\calO(f(|v|))$.
A vertex  $v\in V(\Div'(\calI))\setminus V(\Div(\calI))$ is added to $V(\Div'(\calI))$  (Section~\ref{sec: Subdividing and Coloring}) when handling $\pre_f(\Sigma)$
for some $\Sigma\in\calO$, with a color from $\id_\calO(\Sigma)$.
By \cref{lem:inductive invariants}(\ref{item:carried}), 
$\Sigma=\carr_\calO(f(|v|))$,
and 
this coloring persists in later phases since the procedure never recolors vertices.

To see that $\phi'$ is simplicial, consider an arbitrary simplex $\sigma'\in\Div'(\calI)$.
By Proposition~\ref{prop:properties of pre}(\ref{item:fsigma' contained in a simplex}), 
there is a simplex $\tau_{\sigma'}\in\calO$ such that $f(|\sigma'|) \subseteq |\tau_{\sigma'}|$, and hence
$\{f(|v|)\mid v\in\sigma'\}\subseteq |\tau_{\sigma'}|$.
Next, we derive an abstract analogue of this in terms of $\phi'$, asserting
$\{\phi'(v)\mid v\in\sigma'\}\subseteq \tau_{\sigma'}$.

For every $v\in\sigma'$ we trivially have 
$f(|v|)\subseteq|\carr_\calO(f(|v|))|$, and we just saw
$f(|v|)\subseteq |\tau_{\sigma'}|$.
By the minimality of the carrier, $\carr_\calO(f(|v|))$ is contained in any simplex $\tau\in\calO$ satisfying $f(|v|)\subseteq|\tau|$, and we get $\carr_\calO(f(|v|))\subseteq \tau_{\sigma'}$.
We chose $\phi'(v)\in V(\carr_\calO(f(|v|)))$ that allows us to conclude $\phi'(v)\in \tau_{\sigma'}$.
Since this is true for every $v\in\sigma'$, we indeed get $\{\phi'(v)\mid v\in\sigma'\}\subseteq \tau_{\sigma'}$.
Finally, $\calO$ is a simplicial complex, so every subset of its simplex $\tau_{\sigma'}$ is also a simplex, proving $\phi'(\sigma')=\{\phi'(v)\mid v\in\sigma'\}\in\calO$.
\end{proof}

\begin{lemma}
\label{lem:map carried by delta}
The map $\phi' : \Div'(\calI) \to \calO$ is carried by $\Delta$.
\end{lemma}

\begin{proof}
Fix a simplex $\sigma'\in\Div'(\calI)$, and choose $x\in\interior|\sigma'|$.
By the choice of $x$, we get $\carr_\calI(x)=\carr_\calI(\sigma')$. Since $f$ is carried by $\Delta$, we have
$f(x)\in|\Delta(\carr_\calI(x))|$ for any $x\in|\calI|$, and concretely for the $x$ chosen above. 
Hence,
\[f(x)\in|\Delta(\carr_\calI(\sigma'))|.\]

With this inclusion in hand, and the fact that $\Delta(\carr_\calI(\sigma'))\subseteq\calO$ is a subcomplex, we can consider the carrier of $f(x)$ w.r.t. the complex $\Delta(\carr_\calI(\sigma'))$, and conclude
$\carr_{\Delta(\carr_\calI(\sigma'))}(f(x))=\carr_\calO(f(x))$.
On the other hand, $\carr_{\Delta(\carr_\calI(\sigma'))}(f(x))\in\Delta(\carr_\calI(\sigma'))$, so we get 
\[
\carr_\calO(f(x))\in\Delta(\carr_\calI(\sigma')).
\]

\begin{claim}
    For every $v\in\sigma'$ we have $\carr_\calO(f(|v|))\subseteq\carr_\calO(f(x))$.
\end{claim}
\begin{proof}
Denote $\sigma'=\{v_0,\ldots, v_{\dim(\sigma')}\}$.
We chose $x\in\interior|\sigma'|$, so there exist real positive numbers $\lambda_0,\dots,\lambda_{\dim(\sigma')}$ such that
$
x=\sum_{i=0}^{\dim(\sigma')}  \lambda_i |v_i|
$.
Since $f$ is linear on $\sigma'$, we get 
\[
f(x)=\sum_{i=0}^{\dim(\sigma')}  \lambda_i f(|v_i|).
\]

For each vertex $v_i\in\sigma'$  let $\carr_\calO(f(|v_i|))=\{w^i_0,\ldots,w^i_{d_i}\}$, where $d_i=\dim(\carr_\calO(f(|v_i|)))$.
Then there exist real positive numbers $\gamma^i_0,\dots,\gamma^i_{d_i}$ such that
\[
f(|v_i|)=\sum_{j=0}^{d_i}  \gamma^i_j |w^i_j|.
\]

From the above, we conclude
\[
f(x)=\sum_{i=0}^{\dim(\sigma')}
\sum_{j=0}^{d_i}\lambda_i  \gamma^i_j |w^i_j|
\]
where all the coefficients $\lambda_i\gamma^i_j$ are positive.
Hence, $f(x)$ can be represented using the embeddings of the points $C=\{w^i_j\mid (i,j)\in
\{0,\ldots,\dim(\sigma')\}
\times\{0,\ldots,\dim(\carr_\calO( f(|v_i|))) \} \}$,
and the positivity of the coefficients means no subset of these points suffices. 
Note that some of the $w^i_j$ points may appear multiple times in this writing of the set $C$, but the set should not be interpreted as a multiset.
 
Hence, $\carr_\calO (f(x))=C$, and for each $v_i\in\sigma'$, $\carr_\calO(f(|v_i|))\subseteq\carr_\calO(f(x))$ as claimed.
\end{proof}

Recall that we constructed $\phi'$ so that $\phi'(v)\in V(\carr_\calO(f(|v|)))$. Using the above claim we get 
$\phi'(v)\in V(\carr_\calO(f(x)))$ for every $v\in\sigma'$, so 
$\phi'(\sigma')=\{\phi'(v)\mid v\in\sigma'\}\subseteq V(\carr_\calO(f(x)))$.

We saw that $\carr_\calO(f(x))$ is a simplex in the complex $\Delta(\carr_\calI(\sigma'))$, and every face of a simplex is also a simplex in the same complex, so 
$\phi'(\sigma')\in\Delta(\carr_\calI(\sigma'))$, as desired.
\end{proof}

\subsection{From a Chromatic Map to an Algorithm}
\label{sec:HS}

Finally, we use the chromatic and simplicial map $\phi'$ defined in the last section to prove the existence of an algorithm.

\begin{lemma}
\label{lem:map implies solvability}
Given a chromatic task $(\calI,\calO,\Delta)$, if there is a PL map $f : |\calI| \to |\calO|$ that is carried by $\Delta$ and is finite-to-one, then the task is wait-free solvable.
\end{lemma}

\begin{proof}
By Lemma~\ref{lem:sd' and coloring}, $\Div'(\calI)$ is a refinement of $\Div(\calI)$ and its coloring $\col'$ is both proper and Sperner w.r.t.~$\calI$ (hence $\Div'(\calI)$ is a chromatic subdivision of $\calI$);
by Lemma~\ref{lem:color-preserving-map}, the map $\phi':\Div'(\calI)\to O$ (Definition~\ref{def: the simplicial map}) is well-defined,
simplicial, and color-preserving;
and by Lemma~\ref{lem:map carried by delta}, $\phi'$ is carried by $\Delta$.

The classical ACT (\cite[Theorem 3.1]{HerlihyS99}) asserts that since there is a Sperner-colored chromatic subdivision $\Div'(\calI)$ of $\calI$ and a chromatic simplicial map $\phi':\Div'(\calI)\to\calO$ carried by $\Delta$,
the task is wait-free solvable, which proves the lemma.
\end{proof}

\section{Only-If Direction: Algorithm Implies Map}
\label{sec:alg-to-map}

\begin{lemma}
\label{lem:solvability implies map}
Given a chromatic task $(\calI,\calO,\Delta)$, 
if the task is wait-free solvable then there is a PL map $f : |\calI| \to |\calO|$ 
that is carried by $\Delta$ and is finite-to-one.
\end{lemma}

\begin{proof}
The task is solvable by a wait-free algorithm, so by the ACT (\cite[Theorem 3.1]{HerlihyS99}) 
there is a finite chromatic subdivision $\calP$ of $\calI$ and a chromatic simplicial map $\delta:\calP\to\calO$
carried by~$\Delta$.

The simplicial map $\delta$ induces a PL map $f:|\calP|\to|\calO|$ in a standard way 
(see, e.g.,~\cite[eq.~(3.2.2)]{HerlihyKR13}):
the embedding $|v|$ of a vertex $v\in\calP$ is mapped to 
the embedding of the vertex $|\delta(v)|$ of $\calO$ in $|\calO|$; 
the map is then extended linearly to any other point $x\in|\calP|$.

Next, we prove that $f$ is carried by $\Delta$.
Consider $x\in|\calI|$ and let $\sigma=\carr_\calP(x)$ be its carrier in $\calP$, which exists since $|\calI|=|\calP|$.
By linearity of $f$ and by  $x\in|\sigma|$ we get $f(x)\in|\delta(\sigma)|$.

Since $x\in|\sigma|$, we have $\carr_\calI(x)\subseteq\carr_\calI(\sigma)$.
In fact, this must be an equality: assume otherwise, that there is $\tau\in \calI$ such that $\carr_\calI(x)=\tau\subsetneqq\carr_\calI(\sigma)$.
In this case, the subdivision $
\calP$ of $\calI$ must contain a simplex $\sigma'$ in the subdivision of $\tau$ such that $\carr_\calP(x)=\sigma' \subsetneqq\sigma$. 
But we chose $\carr_\calP(x)=\sigma$, a contradiction.
Hence, $\carr_\calI(x)=\carr_\calI(\sigma)$.

Since $\delta$ is carried by $\Delta$, we have $\delta(\sigma)\in\Delta(\carr_\calI(\sigma))$, and we conclude $\delta(\sigma)\in\Delta(\carr_\calI(x))$.
We hence get that 
$f(x)\in|\Delta(\carr_\calI(x))|$ for any $x\in|\calI|$, and $f$ is indeed carried by $\Delta$.

Finally, since $\calP$ is a chromatic complex and $\delta$ is a chromatic map, we have that for any two vertices $v,v'$ in a simplex $\sigma\in\calP$, both $\id(v)\neq\id(v')$ and $\id(\delta(v))\neq\id(\delta(v'))$.
The latter implies $\delta(v)\neq\delta(v')$.
Thus, the restriction $\left.f\right|_\sigma$ of $f$ to $\sigma$ is bijective, so the size of $\left.f\right|_\sigma^{-1}(y)$ is $1$ for every $y\in f(\sigma)$.
But $\calP$ has finitely many simplices, so a point $y\in|\calO|$ can satisfy $y\in f(\sigma)$ for finitely many simplices $\sigma\in\calP$. 
Each such simplex contributes $1$ to the preimage size of $y$ in $|\calP|$, rendering it finite.
Since $|\calI|=|\calP|$, we are done.
\end{proof}

\section{Application: Renaming Solvability}
\label{section:renaming}

In the \emph{$M$-renaming} task $n$ processes 
without inputs and with process ids taken from an arbitrarily large range
must choose distinct output values in the range $\{1, \ldots, M\}$.
In \emph{weak symmetry breaking (WSB)},
$n$~processes without inputs 
and with ids also taken from an arbitrarily large range
should each output a single bit, 
such that if all processes output, 
then not all of them output the same value.
It is known that $(2n-2)$-renaming is equivalent to WSB~\cite{renVsSA2006}
in terms of solvability, i.e., 
each one is solvable only if the other is.

Fix $n\geq3$, and let $m=2n-1$. 
Rather than solving WSB directly, we use the following reduction
(from~\cite{CastanedaIRR2013tr}, where it is attributed to Eli Gafni): 
first run a standard $(2n-1)$-renaming algorithm 
(cf.~\cite{AWbook}) and thereafter discard the original process ids and use the new names as ids in the WSB task.
Thus, we may consider a system of $m$ processes with unique ids in $[m]$, in which
at most $n$ processes may participate.
Conversely, a renaming algorithm with ids from an arbitrarily large range 
must also work correctly when the ids are in $[m]$.
Thus, solvability of this bounded-identity task is equivalent to solvability of the original task.

\begin{figure}[t]
    \centering
    \includegraphics[width=0.8\linewidth]{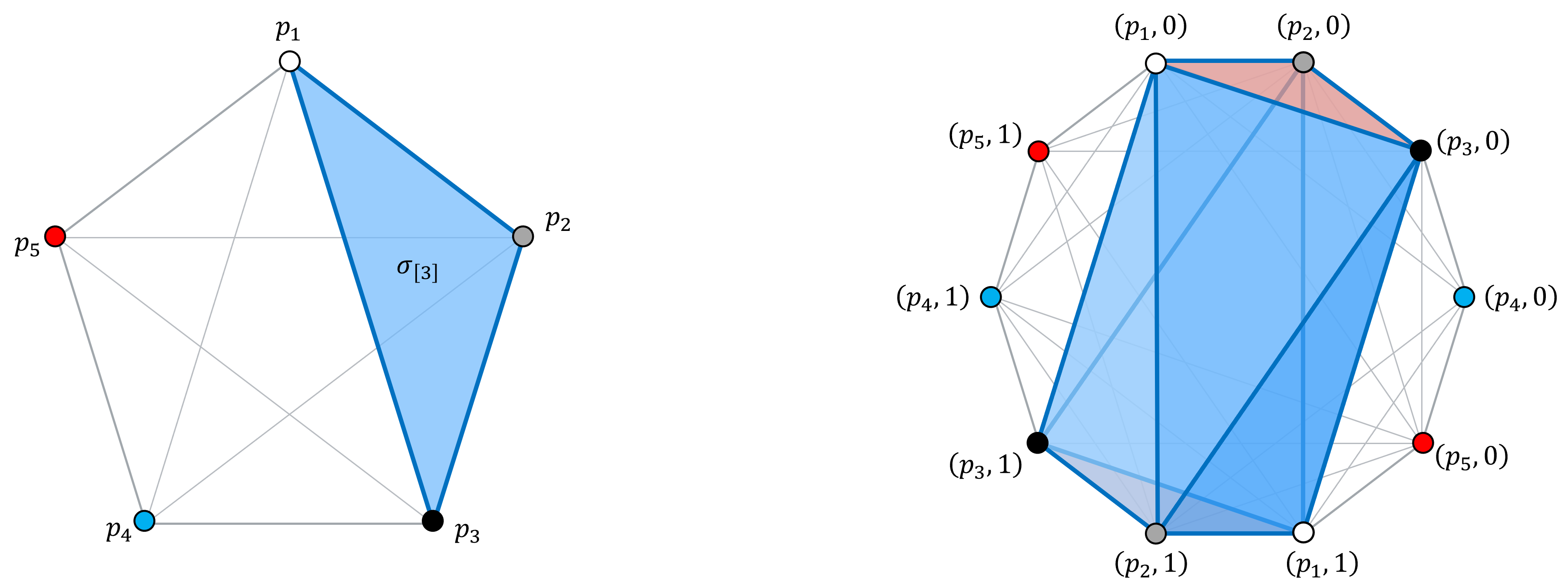}
    \caption{
    Defining WSB with $n=3$.
    \textbf{Left}: $\calI$ is the $2$-skeleton of the simplex $\{p_1,\ldots,p_5\}$;
    \textbf{Right}: $\calO$ is the $2$-skeleton of the cross-polytope $\crosspoly_{[5]}$ 
    with all monochromatic $2$-simplices removed.
    Colored: the input simplex $\sigma_{[3]}=\{p_1,p_2,p_3\}$ and its image under $\Delta$, which is $\crosspoly_{[3]}$ with the all-$0$ and all-$1$ triangles removed.}
    \label{fig:WSB-definition}
\end{figure}

We proceed more formally, as depicted in \cref{fig:WSB-definition}.
Let $\calI$ be the $(n-1)$-skeleton of the simplex on
$p_1,\ldots,p_m$: its faces are the sets of at most $n$ input
vertices. 
For $I\subseteq[m]$, $I\neq\emptyset$, we denote by $\sigma_I=\{p_i:i\in I\}$ the input simplex with ids in $I$.

Let $\crosspoly_I$ be the complex with vertices $(p_i,0),(p_i,1)$,
for $i\in I$, whose simplices contain at most one vertex
of each id.
The second coordinate is the vertex's \emph{binary label}.
This complex is called the boundary of
the $|I|$-dimensional cross-polytope.

Let $\calO$ be the $(n-1)$-skeleton of $\crosspoly_{[m]}$ 
with all monochromatic $(n-1)$-simplices removed, 
retaining their proper faces. 
Thus, an output simplex has at most $n$ vertices,
uses each id at most once, and, if it has $n$ vertices, contains both binary labels. 
For $|I|\leq n$, let $\calO_I$ consist of all simplices of $\calO$ whose vertices have ids only in $I$.
If $|I|<n$, then $\calO_I=\crosspoly_I$;
if $|I|=n$, then $\calO_I$ is obtained from $\crosspoly_I$ by
removing its all-$0$ and all-$1$ facets.
For sets $S,I$ s.t.  $S\subseteq I\subseteq [m]$ and $0<|I|\leq n$, we denote by $\tau_{I,S}$ the output simplex in $\calO_I$ obtained by
choosing $(p_i,1)$ when $i\in S$ and $(p_i,0)$ when $i\in I\setminus S$.

The carrier map $\Delta$ is defined by $\Delta(\sigma_I)=\calO_I$ for every nonempty $I\subseteq[m]$ with $|I|\leq n$;
that is, an input face may use only its own ids in the output.
In the following, we call a map $f:|\calI|\to|\calO|$ \emph{carried}
if $f(|\sigma_I|)\subseteq|\calO_I|$.
In this section, we prove:

\begin{theorem}\label{thm:wsb maps}
There exists a carried PL finite-to-one map
$f:|\calI|\to|\calO|$ if and only if $n$ is not a
prime power. If $n$ is a prime power, there is no carried
continuous map at all. 
\end{theorem}

By relying on notions from simplicial chain map theory, 
Section~\ref{section:chain maps} shows how the conditions 
induced by WSB on shared faces of chain maps imply integer equations.
In Section~\ref{sec:renaming impossibility}, 
we prove that when $n$ is a prime power, 
these equations are inconsistent and therefore 
no such chain map exists.
Since a carried continuous map implies a carried chain map 
(\cref{prop:continuous-to-chain}), 
this implies that no continuous map exists and shows that WSB is not solvable.
In the complementary case, when $n$ is not a prime power,
the equations can be solved, 
allowing to derive a corresponding chain map. 
This chain map is then realized by a carried PL finite-to-one map,
which we do using standard, though non-trivial, degree arguments and a relative PL deformation.
Finally, our characterization theorem (\cref{thm:main}) 
implies the main result of this section:

\WSBthm*

\subsection{Chain Maps and Associated Chains}
\label{section:chain maps}

We first study carried chain maps algebraically, 
and then relate them to continuous maps.

\paragraph{Chains and their boundaries.}
We use standard simplicial-chain conventions~\cite[Section~2.1]{Hatcher2002}.
The notation $[v_0,\ldots,v_d]$ denotes a simplex with its vertices ordered as displayed; this ordering specifies an \emph{orientation},
and exchanging two vertices reverses the orientation of the simplex. 
An \emph{integer $d$-chain} is a formal sum of oriented $d$-simplices with integer coefficients.
Reversing the orientation of a simplex negates the coefficient of this simplex in the chain; 
for example, $[v_0,v_1,v_2,v_3]=-[v_1,v_0,v_2,v_3]$.
Chains are added and subtracted by adding and subtracting 
the coefficients of matching oriented simplices.

The \emph{boundary} operator $\partial$ sends an oriented $d$-simplex $[v_0,\ldots,v_d]$ with $d\geq 1$ to the alternating sum of its oriented $(d-1)$-faces, 
obtained by deleting one vertex at a time and assigning alternating signs to the resulting faces, that is:
\[
\partial[v_0,\ldots,v_d]
 =\sum_{t=0}^d(-1)^t
 [v_0,\ldots,v_{t-1},v_{t+1},\ldots,v_d].
\]
By convention, $\partial[v]=0$ for every vertex $v$.
The boundary operator extends to chains by linearity.
A chain with zero boundary is called a \emph{cycle}. 
Taking the boundary twice gives zero, because each face
obtained by deleting two vertices occurs twice with opposite
signs. 
Thus the boundary of every chain is a cycle.

A \emph{chain map} $F$ assigns to each oriented simplex a chain
of the same dimension, extends linearly to chains, and satisfies,
for every input simplex $\sigma$ of positive dimension:
\begin{equation}
\label{eq:boundary condition}
\partial F(\sigma)=F(\partial\sigma).
\end{equation}

A chain map $F$ from $\calI$ to $\calO$ is \emph{carried by $\Delta$}
if $F(\sigma_I)$ uses only simplices of $\calO_I$;
we call $F$ a \emph{carried chain map}, 
since $\Delta$ is fixed in this section.

Whenever a simplex $\sigma_I$ or $\tau_{I,S}$ appears in a chain, we orient it by ordering its vertices in increasing order of the ids in $I$: 
if $i_0<\cdots<i_d$ are the elements of $I$, then $\sigma_I$ is oriented as $[p_{i_0},\ldots,p_{i_d}]$.

For a carried chain map $F$, regard $F(\sigma_I)$ as a chain in
$\crosspoly_I$. 
For every nonempty $I\subseteq[m]$ with $|I|\leq n$, we can write 
\[ 
F(\sigma_I)=\sum_{S\subseteq I} a_{I,S}\tau_{I,S},
\]
where $a_{I,S}$ is the coefficient of the binary-labeled simplex
$\tau_{I,S}$ in $F(\sigma_I)$.
When $|I|=n$, the two monochromatic facets are absent from
$\calO_I$, so $a_{I,\emptyset}=a_{I,I}=0$.

Given such a chain map $F$,
for every nonempty $J\subseteq[m]$, $|J|\leq n$, we define the signed coefficient $c_J$ of the all-$1$ simplex $\tau_{J,J}$ in $F(\sigma_J)$ to be
\begin{equation}
\label{eq:C_J}
c_J=(-1)^{|J|}a_{J,J}.
\end{equation}

\begin{lemma}
\label{lem:chain-map-coefficients}
Assume $c_J\in\mathbb Z$ are given for every nonempty
$J\subseteq[m]$ with $|J|\leq n$.
There is a unique carried chain map that maps each input
vertex to a single output vertex with coefficient~$1$
and has signed all-$1$ coefficients $c_J$ if and only if
\begin{itemize}
    \item for every $i\in[m]$, $c_{\{i\}}\in\{0,-1\}$;
    \item for every $I\subseteq[m]$ with $|I|=n$,
\begin{equation}\label{eq:top-carrier}
c_I=0,
\qquad
1+\sum_{\emptyset\neq J\subsetneqq I}c_J=0.
\end{equation}
\end{itemize}
When such a chain map exists, its coefficients are given by:
\begin{equation}\label{eq:a_I,S C_J}
a_{I,S}=
\begin{cases}
(-1)^{|S|}
\displaystyle\sum_{S\subseteq J\subseteq I}c_J,
   & \emptyset\neq S\subseteq I\\ \\
1+\displaystyle\sum_{\emptyset\neq J\subseteq I}c_J,
   & S=\emptyset 
\end{cases}
\end{equation}
\end{lemma}

\begin{proof}
For necessity, let $F$ be a carried chain map satisfying the stated vertex requirement.
First suppose $2\leq |I|\leq n$.
Sort the elements of $I$ in increasing order.
Let $i$ be the $t$-th element in this order,
and let $S\subseteq I\setminus\{i\}$.
Compare the coefficients of $\tau_{I\setminus\{i\},S}$ in
$\partial F(\sigma_I)=F(\partial\sigma_I)$.
Only $\tau_{I,S}$ and $\tau_{I,S\cup\{i\}}$ contribute to this face on the left, 
both with boundary sign $(-1)^{t-1}$.
On the right, only $F(\sigma_{I\setminus\{i\}})$ contributes,
with the same sign.
Its coefficients are therefore
$(-1)^{t-1}\bigl(a_{I,S}+a_{I,S\cup\{i\}}\bigr)$ on the left
and $(-1)^{t-1}a_{I\setminus\{i\},S}$ on the right.
Hence
\begin{equation}\label{eq:a_I,S}
a_{I,S}+a_{I,S\cup\{i\}}
   =a_{I\setminus\{i\},S}.
\end{equation}
As $i$ and $S$ vary, these equations compare the coefficients
of all $(|I|-2)$-simplices of $\crosspoly_I$, so together they are
equivalent to $\partial F(\sigma_I)=F(\partial\sigma_I)$.

For all $\emptyset\neq S\subseteq I$ with $|I|\leq n$,
we prove the first line of~\eqref{eq:a_I,S C_J}
by induction on $|I\setminus S|$.
For the base case, $|I\setminus S| = 0$, and hence, $S=I$.
By \eqref{eq:C_J}, $a_{I,I}=(-1)^{|I|}c_I$, as required.
For the induction step, assume $S\subsetneqq I$ and choose $i\in I\setminus S$. 
We have just established $a_{I,S}=a_{I\setminus\{i\},S}-a_{I,S\cup\{i\}}$;
substituting the induction hypothesis gives the required equality:
\[
\begin{aligned}
a_{I,S} 
 & = (-1)^{|S|} \left( \sum_{S\subseteq J\subseteq I\setminus\{i\}} c_J \right)
        - (-1)^{|S|+1} \left( \sum_{S\cup\{i\}\subseteq J\subseteq I} c_J \right) 
        & =(-1)^{|S|} \left( \sum_{S\subseteq J\subseteq I\setminus\{i\}} c_J +  \sum_{S\cup\{i\}\subseteq J\subseteq I} c_J \right)
 =(-1)^{|S|} \sum_{S\subseteq J\subseteq I} c_J .
\end{aligned}
\]

For $S=\emptyset$, we use induction on $|I|$.
For $I=\{i\}$, since $F(p_i)$ is either $[(p_i,0)]$ or $[(p_i,1)]$, 
we have $a_{\{i\},\{i\}}\in\{0,1\}$ and
$a_{\{i\},\emptyset}=1-a_{\{i\},\{i\}}$.
Thus $c_{\{i\}}=-a_{\{i\},\{i\}}\in\{0,-1\}$ and
$a_{\{i\},\emptyset}=1+c_{\{i\}}$.
For $|I|\geq2$, choose $i\in I$.
Using~\eqref{eq:a_I,S}, the induction hypothesis for
$a_{I\setminus\{i\},\emptyset}$, and the first case of
\eqref{eq:a_I,S C_J} for $a_{I,\{i\}}$, 
we obtain $a_{I,\emptyset} =1+\sum_{\emptyset\neq J\subseteq I}c_J$,
which is the second case of~\eqref{eq:a_I,S C_J}.

For $|I|<n$ no coefficients are fixed (to zero).
If $|I|=n$, 
only $\tau_{I,\emptyset}$ and $\tau_{I,I}$ are forbidden output simplices,
and by~\eqref{eq:a_I,S C_J}, their coefficients vanish exactly 
when~\eqref{eq:top-carrier} holds.

For sufficiency, assume the conditions in~\eqref{eq:top-carrier} hold,
together with $c_{\{i\}}\in\{0,-1\}$, and define the coefficients by
\eqref{eq:a_I,S C_J}. 
For $2\leq |I|\leq n$, fix $i\in I$ and
$S\subseteq I\setminus\{i\}$.
The formulas give
$a_{I,S}+a_{I,S\cup\{i\}}=a_{I\setminus\{i\},S}$:
when $S\neq\emptyset$, the terms containing $i$ cancel.
When $S=\emptyset$, the same cancellation leaves
$1+\sum_{\emptyset\neq J\subseteq I\setminus\{i\}}c_J$,
which equals $a_{I\setminus\{i\},\emptyset}$.
Hence, the chain-map identities hold.
 
For $I=\{i\}$, $a_{\{i\},\emptyset}=1+c_{\{i\}}$, and $a_{\{i\},\{i\}}=-c_{\{i\}}$,
so $c_{\{i\}}\in\{0,-1\}$ makes $F(p_i)$ a single output vertex.
Finally, when $|I|=n$, the two equations in~\eqref{eq:top-carrier} give $a_{I,I}=a_{I,\emptyset}=0$.
Every term of $F(\sigma_I)$ uses only ids in $I$,
and the two forbidden terms have zero coefficients when $|I|=n$.
Thus $F(\sigma_I)$ uses only simplices of $\calO_I$, so $F$ is carried.
The coefficient formula determines $F$ uniquely.
\end{proof}

\paragraph{Degree and associated chains.}
For a continuous map $f:S^d\to S^d$ between oriented spheres, $d\geq1$, 
let $\deg(f)\in\mathbb Z$ denote its \emph{degree}~\cite[Section~2.2]{Hatcher2002}.
Informally, the degree counts how many times the source sphere
covers the target sphere, with signs determined by orientation.
For a circle, it is the net number of turns.

\begin{figure}[t]
    \centering
    \includegraphics[width=0.4\linewidth]{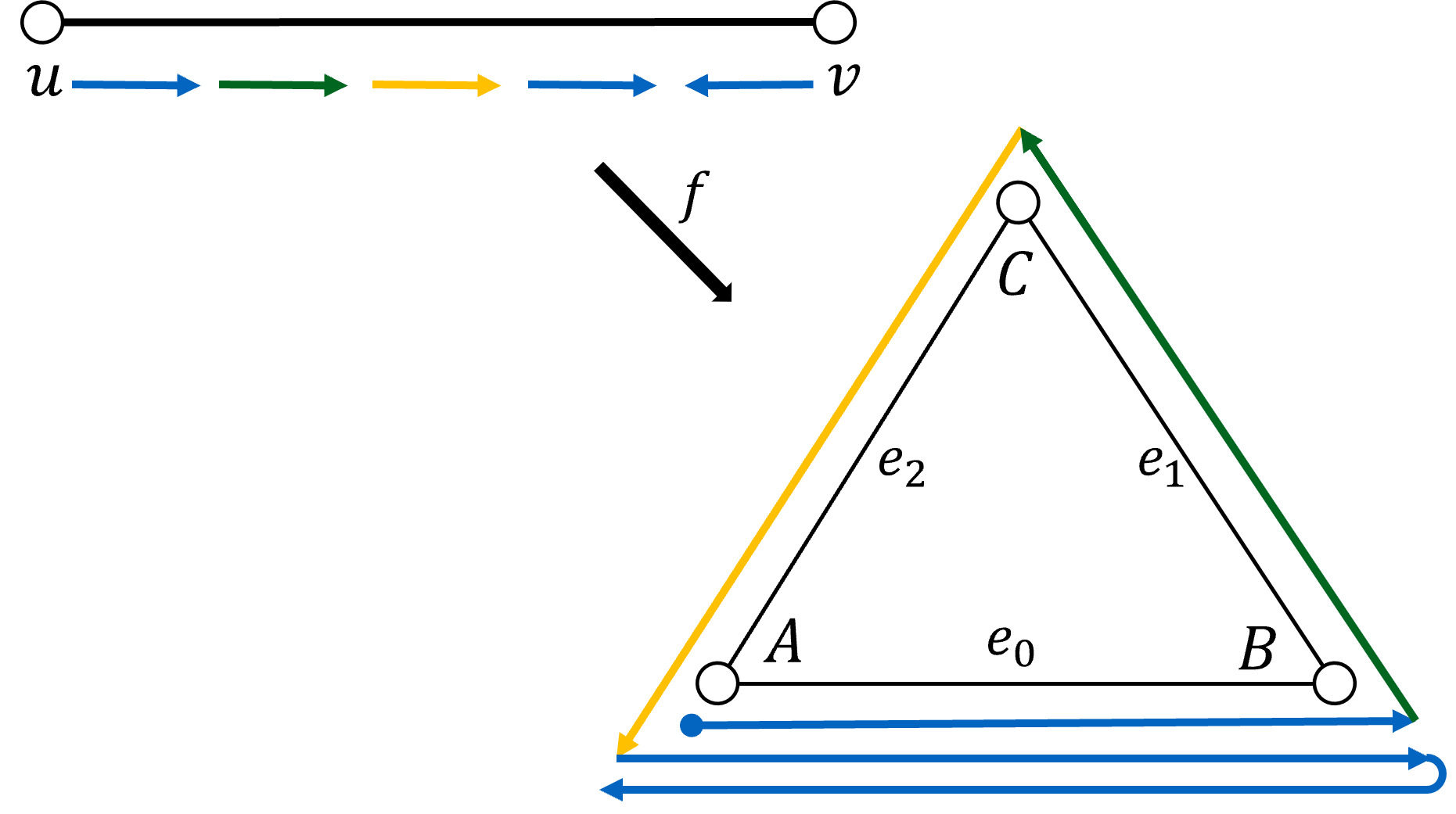}
    \caption{
    Constructing the associated chain in dimension one.
    $f$ wraps the interval $\sigma=[u,v]$ around the boundary of the triangle in the order $e_0,e_1,e_2,e_0,-e_0$,
    so $F(\sigma)=e_0+e_1+e_2+e_0-e_0=e_0+e_1+e_2$.
    Both endpoints map to $A$, so $\partial F(\sigma)=F(v)-F(u)=0$.}
    \label{fig:degree-and-chains}
\end{figure}

Next, we want to associate a chain map with a given continuous map.
Consider a continuous map $f:|\sigma|\to|\calK|$, where $\sigma$ is an
oriented $d$-simplex and $\calK$ is a complex of dimension at most $d$.
Assume that, for each $0\leq d'\leq d$, $f$ maps every
$d'$-dimensional face of $\sigma$ into the $d'$-skeleton of $\calK$.
We construct the \emph{associated chain map} $F$ from the
chains of $\sigma$ and its faces to the chains of $\calK$.
Figure~\ref{fig:degree-and-chains} shows an associated chain map
in dimension one: each traversal of a target edge contributes
$+1$ or $-1$, according to its orientation.

If $d=0$, then $f(|\sigma|)$ is the realization of a vertex
$v$ of $\calK$, and we set $F(\sigma)=[v]$.

Suppose now that $d\geq1$.
For each $d$-simplex $\tau$ of $\calK$, let
$q_\tau:|\calK|\to |\calK|/(|\calK|\setminus\interior|\tau|)$
be the map that collapses
$|\calK|\setminus\interior|\tau|$ to one point.
Since $f(|\partial\sigma|)$ lies in the $(d-1)$-skeleton of $\calK$,
it is contained in $|\calK|\setminus\interior|\tau|$.
Hence $q_\tau\circ f$ is constant on $|\partial\sigma|$ and therefore
induces a map $\bar f_\tau: |\sigma|/|\partial\sigma|
\to |\calK|/(|\calK|\setminus\interior|\tau|)$.
Both spaces are $d$-spheres.
Choose an orientation for $\tau$ and orient the two spheres using the orientations of $\sigma$ and $\tau$.

We now define $F(\sigma)=\sum_{\tau}\deg(\bar f_\tau)\,\tau$,
where the sum is over the $d$-simplices of $\calK$
with their chosen orientations.

Apply the same construction to every face of $\sigma$,
using the corresponding skeleton of $\calK$ as target,
and extend linearly to chains.
The standard compatibility of degree with the boundary
operator~\cite[Section~2.2]{Hatcher2002} gives
$\partial F(\sigma)=F(\partial\sigma)$.
The same holds for every face, so $F$ is a chain map.
We will also use the following fact: deforming $f$ within $|\calK|$
while keeping $|\partial\sigma|$ fixed does not change $F(\sigma)$,
because the degrees $\deg(\bar f_\tau)$ remain unchanged.

For a carried map, every $d'$-dimensional face $\sigma_J$
of $\sigma_I$ (where $J\subseteq I$ and $|J|=d'+1$)
is mapped into $|\calO_J|$.  
Since $\dim\calO_J=d'$ and $\calO_J\subseteq\calO_I$, its image lies in the $d'$-skeleton of $\calO_I$.
Applying the construction on each $\sigma_I$ with target
$\calO_I$ gives compatible chains in $\calO_I$.
This implies:

\begin{proposition}
\label{prop:continuous-to-chain}
If $f:|\calI|\to|\calO|$ is continuous and carried by $\Delta$, 
then its associated chain map $F$ from $\calI$ to $\calO$ is carried.
\end{proposition}

\subsection{Impossibility for Prime Powers}
\label{sec:renaming impossibility}

This section proves the ``only if" direction of \cref{thm:wsb maps},
by showing a stronger statement: 
when $n$ is a prime power, 
there is no carried continuous map from $|\calI|$ to $|\calO|$.
This clearly implies that there is no PL finite-to-one map.

\begin{lemma}\label{lemma:prime-power-impossibility}
If $n=p^a$ for a prime $p$ and $a\geq1$, there is no carried
continuous map $|\calI|\to|\calO|$.
\end{lemma}

\begin{proof}
By \cref{prop:continuous-to-chain}, 
a carried continuous map $|\calI|\to|\calO|$ induces a carried
chain map that maps each input vertex to a single output vertex with coefficient~$1$.
Thus Lemma~\ref{lem:chain-map-coefficients} gives integers
$c_J$ satisfying~\eqref{eq:top-carrier}.
Sum the second equation of~\eqref{eq:top-carrier},
$1+\sum_{\emptyset\neq J\subsetneqq I}c_J=0$,
over all $n$-element subsets $I$ of $[m]$.
Each fixed nonempty $J\subseteq[m]$ with $|J|<n$ is contained in exactly
\[
\binom{2n-1-|J|}{n-|J|}
=
\binom{2n-1-|J|}{n-1}
\]
such sets $I$.
In total, $[m]$ has $\binom{2n-1}{n}=\binom{2n-1}{n-1}$
subsets $I$ of size $n$.
Therefore
\begin{equation}\label{eq:sum binom}
0=
\binom{2n-1}{n-1}
+
\sum_{\substack{\emptyset\neq J\subseteq[m]\\|J|<n}}
\binom{2n-1-|J|}{n-1}c_J.
\end{equation}

Since $p$ divides $\binom p\ell$ for $1\leq\ell<p$,
the binomial theorem gives $(1+x)^p\equiv1+x^p\pmod p$,
sometimes referred to as the ``freshman's dream''.
Applying this identity inductively on $a$ gives
$(1+x)^{p^a}\equiv1+x^{p^a}\pmod p$.
For $0\leq j<n$, 
it follows that $(1+x)^{2n-1-j}\equiv (1+x^n)(1+x)^{n-1-j}\pmod p$.
Comparing the coefficients of $x^{n-1}$ gives
\[
    \binom{2n-1-j}{n-1}\equiv
    \begin{cases}
        1 & \text{if }j=0,\\
        0 & \text{if }1\leq j<n
    \end{cases}
    \pmod p ,
\]
since $(1+x)^{n-1-j}$ has degree smaller than $n-1$ when $j>0$.
Therefore, every term in the sum in~\eqref{eq:sum binom} is zero modulo $p$, while the first term is $1$ modulo $p$.
This gives $0\equiv1\pmod p$, a contradiction.
\end{proof}

\subsection{Possibility for Non-Prime-Powers}
\label{sec:renaming possibility}

In this section, we prove the “if” direction of \cref{thm:wsb maps} in two stages. First, for $n$ not being a prime power, \cref{lem:chain-map-exists} constructs a carried chain map $F$ satisfying $F(p_i)=[(p_i,0)]$ for every $i$ using the classical gcd formula for binomial coefficients and Bézout’s identity. We then realize $F$ by a carried PL finite-to-one map, extending over input faces in increasing dimension.

The extension arguments in \cref{lemma:sphere-filling,lemma:maximal-face-filling} are applications of standard homology and degree theory, together with the classification of sphere maps up to homotopy by their degree. For a face with fewer than $n$ vertices, the carrier is a sphere. In \cref{lemma:sphere-filling}, we first extend the boundary map continuously. The difference between its associated chain and the prescribed chain is a top-dimensional cycle, hence an integer multiple of the sphere’s fundamental cycle. Inserting a sphere map of the appropriate degree corrects this difference without changing the boundary. For a face with $n$ vertices, the carrier is a sphere with the interiors of two opposite facets removed, and has the homotopy type of a sphere of one lower dimension. In \cref{lemma:maximal-face-filling}, the chain-map condition makes the boundary map homologically trivial. The degree classification then implies that it can be continuously deformed to a constant, allowing an extension over the face. The absence of nonzero top-dimensional cycles in this carrier ensures that the extension already realizes the given chain.

We give these standard arguments explicitly to verify the prescribed-chain and fixed-boundary requirements for our carriers. In both cases, \cref{claim:relative-pl}, a consequence of PL general position, makes the extension PL and finite-to-one without changing its boundary or associated chain. Finally, \cref{lem:realize-chain-map} assembles the extensions by induction over the input faces.

\begin{lemma}\label{lem:chain-map-exists}
If $n$ is not a prime power, then there is a carried
chain map $F$ from $\calI$ to $\calO$ satisfying
$F(p_i)=[(p_i,0)]$ for every $i$.
\end{lemma}

\begin{proof}
When $n$ is not a prime power, the binomial coefficients satisfy
\[
    \gcd\left\{\binom n1,\ldots,\binom n{n-1}\right\}=1
\]
(see, e.g.,~\cite[Theorem~1]{mctague2017gcd}).
Since $\binom n1=\binom n{n-1}$, the same holds when omitting the first coefficient.
B\'ezout's identity guarantees the existence of integers $b_2,\ldots,b_{n-1}$ satisfying
\begin{equation}\label{eq:bezout-binomial}
    1+\sum_{r=2}^{n-1}\binom nr b_r=0.
\end{equation}

Next, we choose integers $c_J$ satisfying the conditions of
Lemma~\ref{lem:chain-map-coefficients}.
Its coefficient formula then determines the $a_{I,S}$
and hence a carried chain map.
For every nonempty $J\subseteq[m]$ with $|J|\leq n$, set
\[
c_J=
\begin{cases}
0, & |J|=1\text{ or }|J|=n,\\
b_{|J|}, & 2\leq |J|\leq n-1.
\end{cases}
\]
We have $c_{\{i\}}=0$ for every $i$ and $c_I=0$ for every $n$-element set $I$, 
so~\eqref{eq:bezout-binomial} gives:
\[
1+\sum_{\emptyset\neq J\subsetneqq I}c_J
=
1+\sum_{r=2}^{n-1}\binom nr b_r
=0 .
\]
Lemma~\ref{lem:chain-map-coefficients} therefore gives a carried chain map $F$.
Since $c_{\{i\}}=0$, the coefficient formula gives
$a_{\{i\},\emptyset}=1$ and $a_{\{i\},\{i\}}=0$.
Hence $F(p_i)=[(p_i,0)]$.
\end{proof}

Before constructing the realization, we establish the
deformation tool used on each face.
Claim~\ref{claim:relative-pl} is a consequence of the relative
general-position theorem~\cite[Theorem~5.4]{RourkeSanderson1982PL}.

Informally, a \emph{PL $d$-manifold} is a triangulated space that,
near each point, can be flattened piecewise-linearly into
a region of $\mathbb R^d$, or a half-space at boundary points.
Here, our targets are boundaries of cross-polytopes,
which are PL manifolds without boundary.
Removing the interiors of two disjoint facets gives
PL manifolds with boundary.

\begin{claim}\label{claim:relative-pl}
Let $\sigma$ be a $d$-simplex, $d\geq1$, 
and let $M$ be a PL $d$-manifold, 
possibly with boundary.
If $g:|\sigma|\to M$ is continuous and $g|_{|\partial\sigma|}$ 
is PL and finite-to-one,
then $g$ can be continuously deformed within $M$ to a
PL finite-to-one map, while keeping the map fixed on $|\partial\sigma|$.
\end{claim}

\begin{proof}
First suppose that $M$ has no boundary.
The map $g$ is closed, meaning that it sends closed sets to
closed sets: a closed subset of $|\sigma|$ is compact,
so its image is compact and hence closed in $M$.
Since the boundary restriction is PL and finite-to-one,
the relative general-position theorem
\cite[Theorem~5.4]{RourkeSanderson1982PL},
together with~\cite[Exercise~5.2(3)]{RourkeSanderson1982PL},
allows us to deform $g$ into a PL map that is injective
on each simplex of a suitable finite triangulation,
without changing its restriction to $|\partial\sigma|$.
The resulting map is finite-to-one because the triangulation
has finitely many simplices.

If $M$ has boundary, glue two copies of $M$ along their
corresponding boundary points to obtain a PL $d$-manifold
$N$ without boundary.
Regard $g$ as a map into the first copy and apply the
preceding argument.
The map $\pi:N\to M$ sending both copies to $M$ by their
natural identifications is PL and has at most two preimages
per point.
Composing the resulting deformation with $\pi$ gives a
deformation within $M$, still leaving the restriction to
$|\partial\sigma|$ unchanged.
Its final map is PL and finite-to-one.
\end{proof}

We now construct a carried PL finite-to-one map realizing $F$ by
extending it over input faces in increasing dimension.
Map each input vertex $p_i$ to the output vertex $(p_i,0)$,
in accordance with $F(p_i)=[(p_i,0)]$.
The next lemma handles faces with $2,\ldots,n-1$ vertices;
the maximal faces of $\calI$, which have $n$ vertices,
are handled separately in the subsequent lemma.

\begin{lemma}
\label{lemma:sphere-filling}
Let $F$ be a carried chain map from $\calI$ to $\calO$,
and let $I\subseteq[m]$ satisfy $2\leq |I|<n$.
Suppose that $h:|\partial\sigma_I|\to|\calO_I|$
is PL and finite-to-one and, for every nonempty $J\subsetneqq I$,
maps $|\sigma_J|$ into $|\calO_J|$ with associated chain
$F(\sigma_J)$.
Then $h$ has a PL finite-to-one extension $g:|\sigma_I|\to|\calO_I|$
whose associated chain on $\sigma_I$ is $F(\sigma_I)$.
\end{lemma}

\begin{proof}
To prove the lemma, we first extend $h$ continuously while
making the extension constant on a small region inside $\sigma_I$.
The associated chain of this extension may differ from $F(\sigma_I)$,
and we correct this difference by modifying the map inside that region.
Finally, we make the extension PL and finite-to-one 
while keeping the map fixed on the boundary.

Let $d=|I|-1$.
Then $|\partial\sigma_I|$ is a $(d-1)$-sphere,
while $|\calO_I|=|\crosspoly_I|$ is a $d$-sphere,
being the boundary of the $(d+1)$-dimensional cross-polytope.
Since $h$ is PL, its image is a finite union of simplices
of dimension at most $d-1$, which cannot cover the target $d$-sphere.
Choose a point $p$ outside this image.
The punctured sphere $|\calO_I|\setminus\{p\}$ 
contains the image of $h$ and can be continuously contracted to a point.
Applying this contraction to $h$ gives a continuous deformation
$\eta:|\partial\sigma_I|\times[0,1]\to|\calO_I|$
from $h$ to a constant map with some value $y\in|\calO_I|$.
Thus $\eta(x,0)=h(x)$ and $\eta(x,1)=y$
for every $x\in|\partial\sigma_I|$.

\Cref{fig:sphere-initial-extension} illustrates the construction
for $I=[2]$ (thus $d=1$).
Here $\sigma_I=[p_1,p_2]$, and $\calO_I$ is a $4$-cycle whose
fundamental cycle $Z=Z_I$ follows
$(p_1,0)\to(p_2,0)\to(p_1,1)\to(p_2,1)\to(p_1,0)$.
The boundary map satisfies $h(p_1)=(p_1,0)$ and $h(p_2)=(p_2,0)$.
(This is an arbitrary choice here, but in fact, it matches the lemma's use for chains with $F(p_i)=[(p_i,0)]$.) 
For illustration, the prescribed chain is
$F(\sigma_I)=[(p_1,0),(p_2,0)]+Z$.
The initial extension in this example realizes $[(p_1,0),(p_2,0)]-Z$, 
which requires a $+2Z$ correction.

\begin{figure}[t]
    \centering
    \includegraphics[width=\textwidth]
        {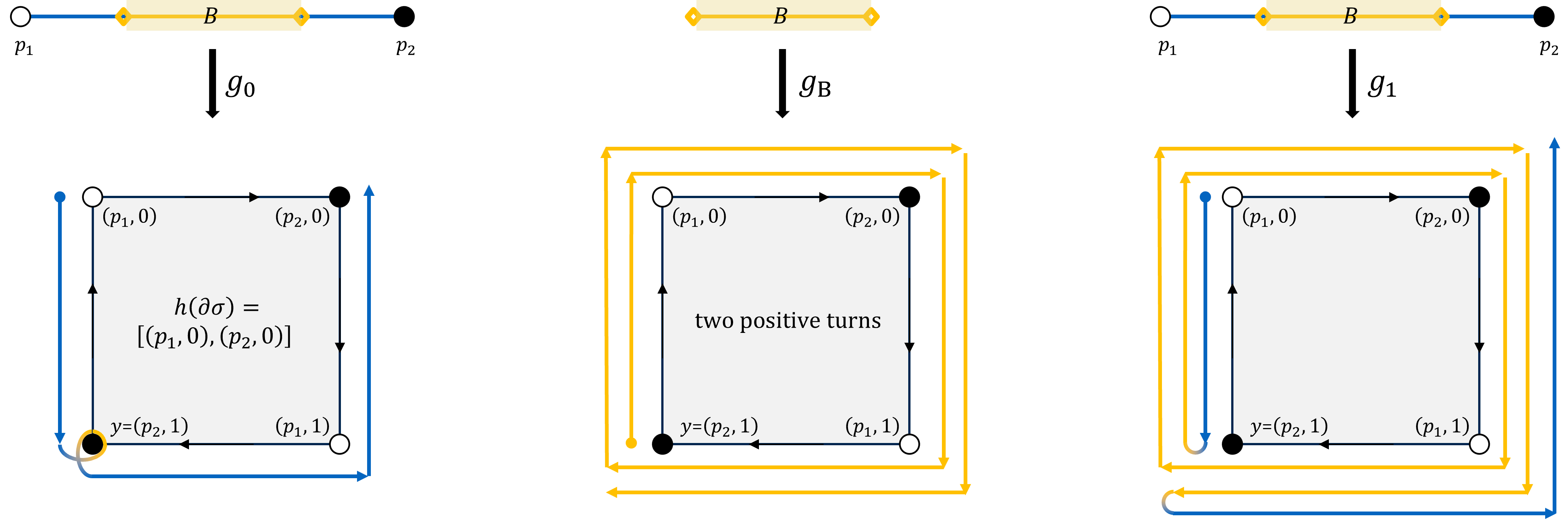}
\caption{Proof of \cref{lemma:sphere-filling},
for $I=[2]$ and $\sigma=\sigma_I=[p_1,p_2]$.
Here $y=(p_2,1)$ and $Z=Z_I$ is the clockwise circuit.
\textbf{Left}: The initial extension $g_0$ collapses $B$ to $y$ (i.e., $g_0(B)=\{y\}$), 
and gives the associated chain $G_0(\sigma)=[(p_1,0),(p_2,0)]-Z$.
\textbf{Center}: The map $g_B$ wraps $B$ twice around the target,
yielding the required correction $+2Z$.
\textbf{Right}: Inserting $g_B$ gives the blue--yellow--blue traversal
realizing $F(\sigma)$.}
\label{fig:sphere-initial-extension}
\end{figure}

Let $c$ be the barycenter of $\sigma_I$, and define
$b(z)=(z+c)/2$ for $z\in|\sigma_I|$.
The image $B=b(|\sigma_I|)$ is a smaller simplex lying
inside $\interior|\sigma_I|$.
Every point of $|\sigma_I|\setminus\interior B$ 
has a unique representation $(1-t)x+t b(x)$,
where $x\in|\partial\sigma_I|$ and $t\in[0,1]$.
Define a continuous map $g_0$ from this region to $|\calO_I|$ by
\[
g_0\big((1-t)x+t b(x)\big)=\eta(x,t).
\]
At the outer endpoint of each segment, $t=0$, 
the map agrees with $h$.
At the inner endpoint, $t=1$, 
its value is $y$.
Extend $g_0$ over $B$ by setting $g_0(z)=y$ for every $z\in B$.
The definitions agree on $\partial B$, so together they give
a continuous extension
$g_0:|\sigma_I|\to|\calO_I|$ of $h$ that is constant on $B$.
\Cref{fig:sphere-initial-extension}(left) shows this extension,
with the inner interval $B$ mapped constantly to $y=(p_2,1)$.

We will replace the constant map on $B$ by a map of a suitable degree. 
To determine which degree is needed, 
we first compare the associated chain of this initial extension with $F(\sigma_I)$;
their difference will tell us how much the map on $B$ must contribute.
Let $G_0$ be the associated chain map of $g_0$.
Since $h$ induces $F$ on the proper faces of $\sigma_I$
and $F$ is a chain map,
$
\partial G_0(\sigma_I)
   =F(\partial\sigma_I)
   =\partial F(\sigma_I).
$
Consequently, $\partial\bigl(F(\sigma_I)-G_0(\sigma_I)\bigr)=0$
and $F(\sigma_I)-G_0(\sigma_I)$ is a $d$-cycle in $\crosspoly_I$.

Consider the $d$-chain $Z_I$ consisting of all facets of
$\crosspoly_I$ with alternating signs:
\[
Z_I=\sum_{S\subseteq I}(-1)^{|S|}\tau_{I,S}.
\]
In $\partial Z_I$, every $(d-1)$-face occurs twice with
opposite coefficients, so $Z_I$ is a cycle.
Conversely, in any $d$-cycle, cancellation along a shared
$(d-1)$-face forces the coefficients of adjacent facets
to be opposite.
Starting with coefficient $q$ on $\tau_{I,\emptyset}$
and changing the labels in $S$ therefore gives coefficient
$q(-1)^{|S|}$ on $\tau_{I,S}$.
Thus every $d$-cycle is a multiple of $Z_I$.
In particular, for some $q\in\mathbb Z$,
\begin{equation}\label{eq:F-G_0}
F(\sigma_I)-G_0(\sigma_I)=qZ_I.
\end{equation}
In \cref{fig:sphere-initial-extension},
the discrepancy is $2Z_I$, so $q=2$.

Orient $|\calO_I|$ according to $Z_I$ and $B$ according
to $\sigma_I$.
Identify $B/\partial B$ with $S^d$, preserving the
orientation inherited from $B$.

Since maps $S^d\to S^d$ exist with every integer degree
\cite[Corollary~4.25]{Hatcher2002}, there is a degree-$q$ map
from $B/\partial B$ to $|\calO_I|$
that sends the collapsed boundary point to $y$.
Composing with the quotient map $B\to B/\partial B$ gives
a map $g_B:B\to|\calO_I|$ that is constant with value $y$
on $\partial B$.
For $d=1$, we can choose $g_B$ to traverse the target
circle $|q|$ times, with direction determined by the
sign of $q$;
we do so in \Cref{fig:sphere-initial-extension}(center) for~$q=2$.

Let $g_1$ be obtained from $g_0$ by replacing $g_0|_B$
with $g_B$, as depicted in \Cref{fig:sphere-initial-extension}(right).
Since $g_B$ agrees with $g_0|_B$ on $\partial B$,
$g_1$ is a continuous extension of $h$.
Let $G_1$ be the associated chain map of $g_1$.

For each facet $\tau_{I,S}$, collapse the complement 
of its interior to a point,
and orient the resulting $d$-sphere by the orientation of $\tau_{I,S}$.
The resulting quotient map has degree $(-1)^{|S|}$,
the coefficient of $\tau_{I,S}$ in $Z_I$.
By multiplicativity of degree, composing the inserted
degree-$q$ sphere map with this quotient map gives degree
$q(-1)^{|S|}$.
By additivity of degree, replacing the constant map on $B$
by this insertion therefore changes the coefficient of
$\tau_{I,S}$ by $q(-1)^{|S|}$.
Therefore $G_1(\sigma_I)-G_0(\sigma_I)=qZ_I$.
Together with~\eqref{eq:F-G_0}, this gives
$G_1(\sigma_I)=F(\sigma_I)$.

By Claim~\ref{claim:relative-pl}, deform $g_1$, 
keeping the boundary fixed, 
to a PL finite-to-one map $g:|\sigma_I|\to|\calO_I|$.
Let $G$ be the associated chain map of $g$.
Since the deformation leaves the map unchanged on the boundary,
the associated chain is unchanged.
Thus $G(\sigma_I)=G_1(\sigma_I)=F(\sigma_I)$.
\end{proof}

We next handle the maximal input faces, which have $n$ vertices.
Their carriers are obtained from cross-polytope boundaries
by removing the interiors of two disjoint facets.

\begin{lemma}\label{lemma:maximal-face-filling}
Let $F$ be a carried chain map from $\calI$ to $\calO$,
and let $I\subseteq[m]$ satisfy $|I|=n$.
Suppose that $h:|\partial\sigma_I|\to|\calO_I|$
is PL and finite-to-one and, for every nonempty $J\subsetneqq I$,
maps $|\sigma_J|$ into $|\calO_J|$ with associated chain
$F(\sigma_J)$.
Then $h$ has a PL finite-to-one extension
$g:|\sigma_I|\to|\calO_I|$
whose associated chain on $\sigma_I$ is $F(\sigma_I)$.
\end{lemma}

\begin{proof}
We first show that $h$ can be continuously deformed to a
constant map within $|\calO_I|$, and hence extended over
$|\sigma_I|$.
We then make the extension PL and finite-to-one.
Finally, we show that its associated chain must equal
$F(\sigma_I)$, without needing the correction used in
Lemma~\ref{lemma:sphere-filling}.

Let $d=n-1$.
The complex $\crosspoly_I$ is the boundary of a
$(d+1)$-dimensional cross-polytope, 
and the complex $\calO_I$ is obtained from $\crosspoly_I$ 
by removing the interiors of its two disjoint all-$0$ and all-$1$ facets.
Choose a PL bijection identifying $|\calO_I|$ with
$S^{d-1}\times[0,1]$.
Let $r:|\calO_I|\to S^{d-1}$ be the projection
that forgets the $[0,1]$ coordinate.

The associated $(d-1)$-chain of $h$ is
$F(\partial\sigma_I)=\partial F(\sigma_I)$.
We use this equality to show that $r\circ h$ has degree zero.

Since $h$ and $r$ are PL, subdivide the triangulations of
$|\partial\sigma_I|$, $|\calO_I|$, and $S^{d-1}$
so that both maps are simplicial
\cite[Theorem~2.15]{RourkeSanderson1982PL},
and hence act directly on simplicial chains.
Let $D$ be the $d$-chain obtained from $F(\sigma_I)$ by
replacing each simplex by the sum of its smaller simplices,
with the same coefficient and compatible orientations.
The associated chain of $h$ in this subdivision is
$\partial D$: subdivision preserves both boundaries
and the signed counts defining the associated chain.

Let $R$ be the chain map induced by $r$.
Since its target has dimension $d-1$, 
it sends every $d$-chain to zero.
The associated chain of $r\circ h$ is therefore
$R(\partial D)=\partial R(D)=0$.
Thus $r\circ h$ has degree zero.

Since $d-1=n-2\geq1$,
a degree-zero map $S^{d-1}\to S^{d-1}$
can be continuously deformed to a constant map
\cite[Corollary~4.25]{Hatcher2002}.
Using the identification $|\calO_I|\cong S^{d-1}\times[0,1]$,
first move every value $(u,t)$ of $h$ to $(u,1/2)$,
continuously and without changing $u$.
The resulting map is $(r\circ h,1/2)$.
Since $r\circ h$ can be continuously deformed to a constant,
so can this map.
Thus $h$ can be continuously deformed to a constant map
within $|\calO_I|$.

As in Lemma~\ref{lemma:sphere-filling},
use this deformation along segments from the boundary
toward the barycenter to obtain a continuous extension
$g_0:|\sigma_I|\to|\calO_I|$ of $h$.

By Claim~\ref{claim:relative-pl}, deform $g_0$, keeping the
boundary fixed, to a PL finite-to-one map
$g:|\sigma_I|\to|\calO_I|$.
Let $G$ be the associated chain map of $g$.

Since the boundary map is $h$,
$\partial G(\sigma_I)=F(\partial\sigma_I)=\partial F(\sigma_I)$.
Hence $G(\sigma_I)-F(\sigma_I)$ is a $d$-cycle in $\calO_I$.
Viewed as a chain in $\crosspoly_I$, it must equal $qZ_I$
for some $q\in\mathbb Z$, by the cancellation argument
in the proof of Lemma~\ref{lemma:sphere-filling}.
Its coefficient on either missing facet is zero,
whereas $Z_I$ has coefficient $1$ or $-1$ there.
Therefore $q=0$, so $G(\sigma_I)=F(\sigma_I)$.
\end{proof}

\begin{lemma}
\label{lem:realize-chain-map}
Let $F$ be a carried chain map from $\calI$ to $\calO$
such that $F(p_i)=[v_i]$ for some vertex
$v_i\in\calO_{\{i\}}$ for every $i$.
Then there is a carried PL finite-to-one map
$f:|\calI|\to|\calO|$ whose associated chain map is $F$.
\end{lemma}

\begin{proof}
We construct $f$ inductively over the faces of $\calI$.
For each vertex $p_i$, set $f(p_i)=v_i$.

Suppose that $f$ has been constructed on all faces of
dimension less than $d$, 
is carried, PL and finite-to-one there, 
and realizes $F$ on those faces.
Let $\sigma_I$ be a $d$-dimensional input face, with $d\geq1$.
Let $h=f|_{|\partial\sigma_I|}$.
The map $h$ is PL and finite-to-one by the induction hypothesis and
the fact that $\partial\sigma_I$ has only finitely many faces.

First suppose that $d<n-1$.
Then Lemma~\ref{lemma:sphere-filling} extends $h$ over
$|\sigma_I|$ by a PL finite-to-one map into $|\calO_I|$
whose associated chain on $\sigma_I$ is $F(\sigma_I)$.

If $d=n-1$, Lemma~\ref{lemma:maximal-face-filling}
provides the required PL finite-to-one extension over
$|\sigma_I|$, again with image in $|\calO_I|$
and associated chain $F(\sigma_I)$.

Proceeding in increasing dimension defines $f$ on all of
$|\calI|$.
At every step the previously defined boundary is kept fixed, so the
maps on different faces agree on their intersections.
Moreover, each $|\sigma_I|$ is mapped into $|\calO_I|$, so the
resulting map is carried.
The resulting map is PL because its restrictions to the
finitely many input simplices are PL and agree on their
intersections.
Finally, the preimage of any point is the union of its preimages in
finitely many input simplices, each of which is finite.
Hence $f$ is finite-to-one.
\end{proof}

\section{Discussion and Open Questions}
\label{sec:discussion}

We give a new characterization of wait-free solvability for arbitrary chromatic tasks: a task $(\calI,\calO,\Delta)$ is solvable if and only if there exists a $\Delta$-carried PL map $f:|\calI|\to|\calO|$ that is finite-to-one.  This replaces the explicit quantification over chromatic subdivisions and simplicial decision maps by a geometric criterion on the original input and output complexes.  

The renaming application clarifies the role of our characterization.  The fixed-complex formulation of weak symmetry breaking is already enough for the lower bound: solvability would imply the existence of a carried continuous map, while the chain-map equations show that no such map exists when $n$ is a prime power.  
The upper bound is different.  For non-prime-powers, the same equations yield a carried chain map that we realize as a carried PL finite-to-one map; the ACT alone does not turn such a map into an algorithm. This is exactly what our characterization achieves: it converts the geometric realization into wait-free solvability.

Several questions remain open.  Our characterization is existential, and it would be interesting to understand the complexity of the protocols obtained from PL finite-to-one maps, in particular from the maps arising in our renaming proof.  Another direction is to investigate whether the same viewpoint can shed light on renaming with smaller namespaces.  More broadly, we hope that other distributed tasks admit useful direct geometric formulations, allowing techniques from topology and algebra to be applied without first constructing suitable chromatic subdivisions.

\subsubsection*{AI methodology}
The abstract, introduction, preliminaries, and the solvability characterization (\cref{thm:main}) and its proof (Sections~\ref{sec:main theorem}--\ref{sec:alg-to-map}) are completely human-made, with only AI use for polishing the writing. The same holds for the discussion and the M\"{o}bius Untangle task example (Appendix~\ref{sec: Mobius}).

Using the main theorem and the $(2n-1)$-renaming reduction described in \cref{section:renaming},
we cast renaming solvability as a clean mathematical question about maps between complexes.
We then started studying the use of chain maps for equivariant mappings and the topological Tverberg theorem.
In this context, 
we used AI to adapt such techniques to the mathematical question we derived from renaming.

\cref{sec:continuous-counterexample} was written with intensive use of AI.

We used GPT-6 Astra.
All proofs were rewritten and verified by the authors.

The figures were all drawn by the authors, except for the ones in \cref{sec:continuous-counterexample}.

\appendix
\section*{Appendices}
\section{Continuous Finite-to-One Maps do not Imply Solvability}
\label{sec:continuous-counterexample}

Theorem~\ref{thm:main} characterizes task solvability by the existence
of a PL finite-to-one map carried by the task specification.
Continuous maps suffice for colorless tasks~\cite[Theorem~4.3.1]{HerlihyKR13},
and also underlie the three-process characterization~\cite{AttiyaFPR2025}.
Can we therefore replace \emph{PL} by \emph{continuous} in our characterization,
while retaining the finite-to-one condition? The answer is no. 
To prove this, 
we construct a finite task for six processes that admits a continuous finite-to-one map
(in fact, a homeomorphism),
but no PL finite-to-one map
carried by that specification.
By Lemma~\ref{lem:solvability implies map}, the task is therefore not wait-free solvable.
We write $S^d$ for the $d$-sphere, equipped with its standard PL structure,
and $B^d$ for the closed $d$-ball.

\begin{figure}[tb]
    \centering
    \includegraphics[width=\linewidth]{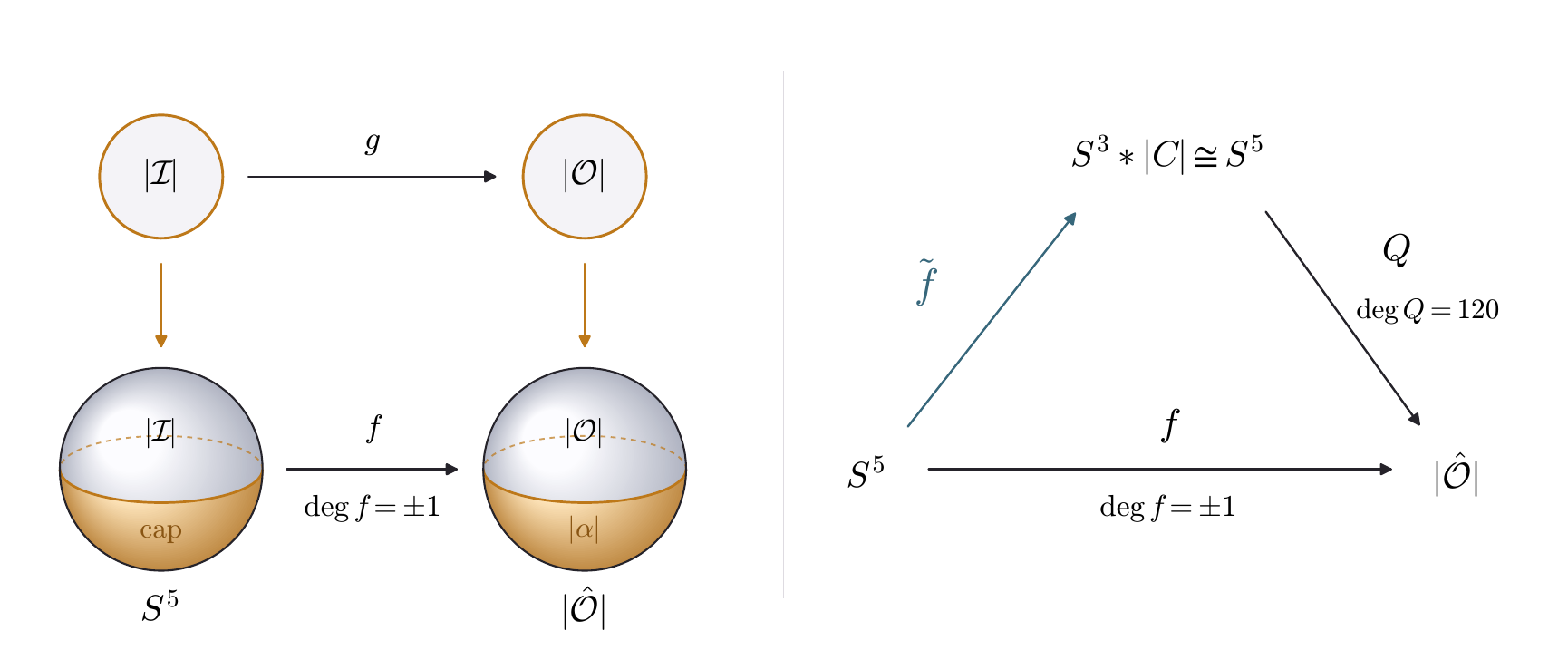}
    \caption{%
    \textbf{Left}: Extending $g$ over the attached cone gives a
    PL finite-to-one map $f:S^5\to|\hat{\calO}|$ of degree~$\pm1$.
    \textbf{Right}: Writing $f=Q\circ\tilde f$ gives
    $\deg f=120\,\deg\tilde f$, contradicting $\deg f=\pm1$.
}
    \label{fig:poincare-task}
\end{figure}

\begin{figure}[tb]
    \centering
    \includegraphics[width=\linewidth]{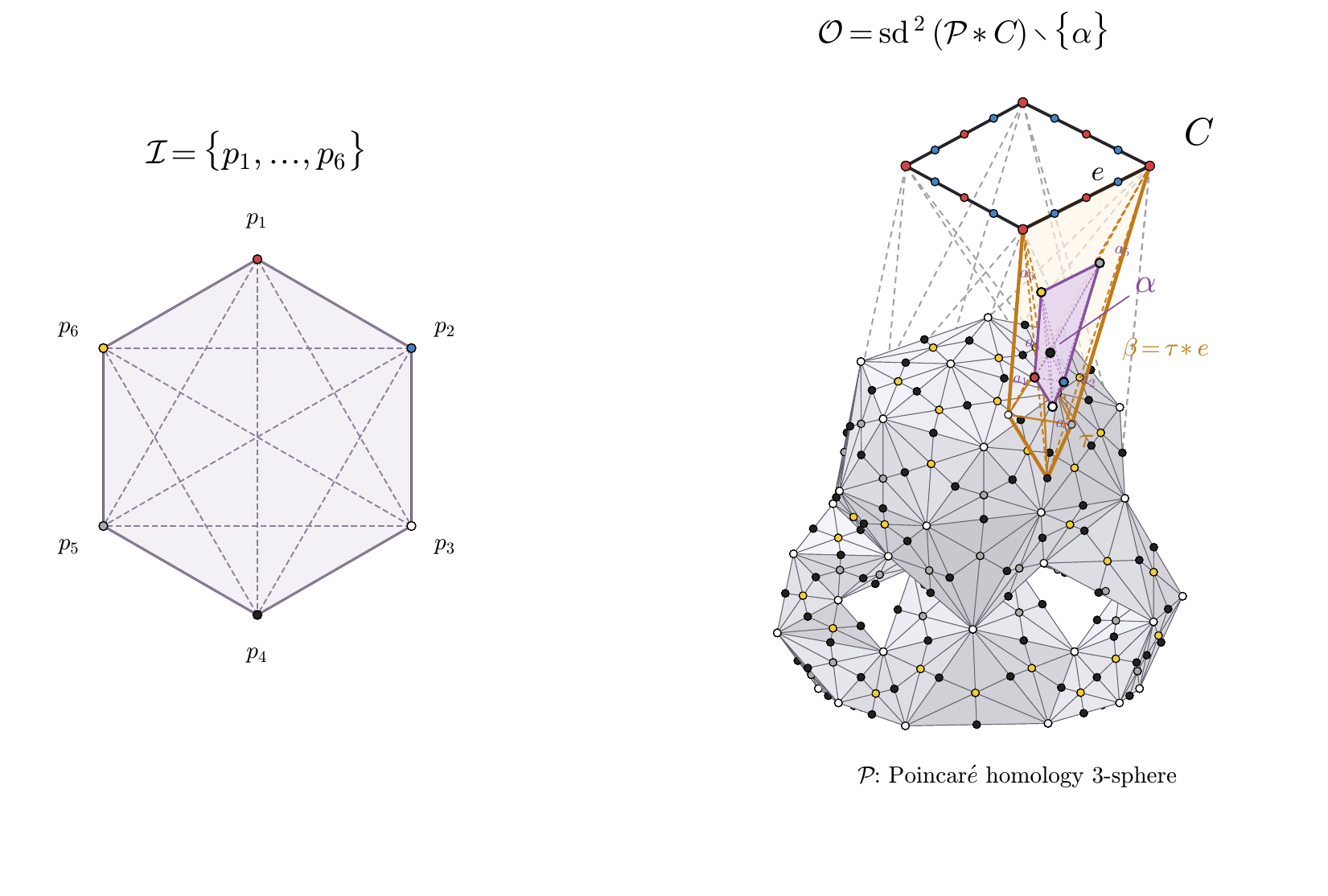}
    \caption{
    \textbf{Left}: $\calI$ is one $5$-simplex.
    \textbf{Right}: the orange join facet $\beta=\tau*e$ is subdivided twice;
    the purple facet $\alpha$ of this subdivision is then removed.
    The vertices $p_i$ of $\calI$ and $a_i$ of $\alpha$ have matching process colors.
    The cycle on top is $\barysd^{2}C$, the picture
    at the bottom schematically represents $\barysd^{2}\calP$,
    and the dashed connections indicate the original join edges 
    (and their subdivision is omitted).}
    \label{fig:poincare-output}
\end{figure}

\paragraph{Overview.}
We define a $6$-process task, as depicted in Figure~\ref{fig:poincare-output}.
The input complex is one $5$-simplex and all its faces.
To define the output complex,
we start with the Poincar\'e homology sphere,
a closed three-dimensional manifold with the same integer homology as $S^3$,
but with nontrivial fundamental group.
Its double suspension is homeomorphic to $S^5$,
but the particular triangulation constructed below is not PL homeomorphic to $S^5$.
After subdividing and removing one interior facet,
denoted $\alpha$, we obtain the output complex,
whose realization is a topological $5$-ball.
Whenever fewer than six processes participate,
each deciding process $i$ must output a designated vertex $a_i\in\alpha$.
When all processes participate, deciding on any simplex of $\calO$ is allowed,
subject to preserving the colors (ids).
These requirements allow us to
define a map from $|\partial\calI|$ to $|\partial\alpha|$, 
sending each proper input face linearly to faces of $\alpha$.
In Theorem~\ref{thm:continuous-counterexample},
this map extends to a continuous finite-to-one map carried by $\Delta$.
If a PL finite-to-one map carried by $\Delta$ existed,
we could attach a ball along $|\partial\calI|$ and extend the map
over this ball into the missing simplex $|\alpha|$.
This would give a PL finite-to-one map
$f:S^5\to|\hat{\calO}|$ of degree $\pm1$.
However, Lemma~\ref{lem:suspension-degree} requires $\deg f$
to be divisible by $120$, which neither $1$ nor $-1$ is.
The factor $120$ comes from the number of sheets in the universal
covering of the Poincar\'e sphere.
Figure~\ref{fig:poincare-task}(left) illustrates the extension,
and Figure~\ref{fig:poincare-task}(right) illustrates the
contradiction between the two requirements on its degree.

\paragraph{The task.}
Let $P$ be the Poincar\'e homology $3$-sphere.
We use two facts about it.
First, $P=S^3/I^*$, where $I^*$ is the binary icosahedral group of order $120$,
so $P$ has an orientation-preserving universal covering $q:S^3\to P$ of degree $120$
\cite[Section~1.3, p.~75]{Hatcher2002}.
Second, its double suspension is homeomorphic to $S^5$,
by the Edwards--Cannon double suspension theorem
\cite[Introduction, Double Suspension Theorem, p.~v]{Edwards}.

Figure~\ref{fig:poincare-output} illustrates the input and output complexes.
Let $\calP$ be a finite triangulation of $P$,
and let $C$ be a cycle on four vertices.
We consider the join of both, $\calP*C$,
which realizes the double suspension of $P$.
Write $\barysd$ for barycentric subdivision and consider $\hat\calO=\barysd^{\,2}(\calP*C)$,
with the following coloring: every vertex corresponding to a nonempty face $\tau$ of $\barysd (\calP*C)$ receives the color $\dim\tau+1$.
This is a proper coloring using the color set $[6]$.

Choose a facet $\beta$ of $\calP*C$.
The second subdivision contains a facet $\alpha$ entirely in $\interior|\beta|$.
Indeed, choose a maximal chain of faces of $\barysd\beta$
that starts with its vertex $b_\beta$, the barycenter of $\beta$.
The barycenters of those faces are the vertices of $\alpha$.
Each is an average that includes the interior point $b_\beta$,
so all lie in $\interior|\beta|$.
In particular, $|\alpha|$ is disjoint from $|C|$:
although $\beta$ includes an edge of $C$, that edge lies in its boundary.
Write $\alpha=\{a_1,\ldots,a_6\}$, with $a_i$ of color $i$.

Let $\calI$ be the simplex $\{p_1,\ldots,p_6\}$, together with all its faces,
and let $\calO=\hat\calO\setminus\{\alpha\}$,
where only the facet $\alpha$ is removed,
retaining all its proper faces.
To define $\Delta$, require every deciding process $i$ (whose input vertex is $p_i$) to output $a_i$
when fewer than six processes participate;
when all processes participate, allow all simplices of $\calO$.
For $I\subseteq[6]$, let
$\sigma_I=\{p_i:i\in I\}$ and $\alpha_I=\{a_i:i\in I\}$, and set
\[
\Delta(\sigma_I)=
\begin{cases}
\text{$\alpha_I$ (and all its faces)},&I\subsetneqq[6],\\
\calO,&I=[6].
\end{cases}
\]
The carrier is monotone and respects process colors,
so $(\calI,\calO,\Delta)$ is a finite chromatic task.

\paragraph{Degrees of PL finite-to-one maps.}
We will show that a PL finite-to-one map carried by $\Delta$
would extend to a PL finite-to-one map
$f:S^5\to|\hat{\calO}|$ of degree $\pm1$.
The following lemma rules this out by showing that
the degree of every such $f$ is divisible by $120$.

The proof uses the fact that the preimage of the circle $|C|$
under a PL finite-to-one map is a finite graph embedded
piecewise linearly in the standard PL $5$-sphere.
Its complement is simply connected, which allows us to apply
the covering-space lifting criterion there.

\begin{lemma}
\label{lem:suspension-degree}
Every PL finite-to-one map $f:S^5\to|\hat\calO|$ has degree divisible by $120$.
\end{lemma}

\begin{proof}
We identify $|\hat{\calO}|$ with $P*|C|$,
since subdivision leaves the realization unchanged.
Consider
\[
Q=q*\operatorname{id}_{|C|}:S^3*|C|\longrightarrow P*|C|=|\hat\calO|.
\]
The source is a $5$-sphere.
Away from the two copies of the circle,
$Q$ is a $120$-sheeted covering: in the join, it applies $q$ to the first coordinate
and leaves the circle coordinate and the join parameter unchanged.
With compatible orientations, $\deg Q=120$:
a point off the circle has $120$ preimages, each of local degree~$1$
\cite[Proposition~2.30]{Hatcher2002}.
In contrast, a point \emph{on} the target circle has exactly one preimage under $Q$,
namely the corresponding point on the source circle.

Set $A=f^{-1}(|C|)$.
By Lemma~\ref{lem:pl-simplicial-approx}, subdivide the source sphere and $\hat\calO$ so that $f$ is simplicial.
Being finite-to-one, $f$ is injective on each simplex,
by the dimension argument of Lemma~\ref{lem: dim of pre}.
Thus $A$ is a finite graph embedded piecewise linearly in $S^5$.

As in the proof of Claim~\ref{claim:relative-pl},
we use PL general position while keeping the boundary fixed.
Here it allows paths and disks in $S^5$ to be perturbed so that their images
are disjoint from $A$, while keeping any boundary already disjoint from $A$ fixed
\cite[Theorems~5.3 and 5.4]{RourkeSanderson1982PL}.
Every loop in the complement $S^5\setminus A$ is homotopic there to a PL loop.
Since $S^5$ is simply connected, this PL loop bounds a disk in $S^5$.
That disk can be moved off $A$ while fixing its boundary:
the sum of the dimensions of the disk and $A$ is at most $2+1$,
less than the ambient dimension $5$.
Hence the complement is simply connected.
The covering-space lifting criterion~\cite[Proposition~1.33]{Hatcher2002} therefore gives a lift
\[
\tilde f:S^5\setminus A\longrightarrow (S^3*|C|)\setminus|C|
\]
satisfying $Q\circ\tilde f=f|_{S^5\setminus A}$;
this is what it means to lift $f|_{S^5\setminus A}$ through $Q$.

Extend $\tilde f$ to every $x\in A$ by assigning the unique point of $Q^{-1}(f(x))$.
This extension is continuous:
if $x_j\to x\in A$, compactness of $S^3*|C|$ gives convergent subsequences of $\tilde f(x_j)$,
and every subsequential limit must lie in the singleton $Q^{-1}(f(x))$.
Thus $f=Q\circ\tilde f$ on the whole sphere,
and multiplicativity of degree gives
\[
\deg f=\deg Q\cdot\deg\tilde f=120\,\deg\tilde f.\qedhere
\]
\end{proof}

\begin{theorem}
\label{thm:continuous-counterexample}
There exists a task $(\calI,\calO,\Delta)$ for six processes
that admits a continuous finite-to-one map carried by $\Delta$,
but no PL finite-to-one map carried by $\Delta$.
This task has no wait-free solution.
\end{theorem}

\begin{proof}
We prove that the task constructed above has the properties claimed in the theorem.
As recalled above, the double suspension of $P$ is homeomorphic
to $S^5$.
Since subdivision leaves the realization unchanged,
$|\hat{\calO}|\cong S^5$.
Since we chose $|\alpha|$  strictly inside the facet $|\beta|$,
small expansions and contractions of $|\alpha|$ with its barycenter fixed
remain inside $|\beta|$.
The boundaries of these simplices give a neighborhood of
$|\partial\alpha|$ homeomorphic to
$|\partial\alpha|\times(-1,1)$, with $|\partial\alpha|$
corresponding to $|\partial\alpha|\times\{0\}$.
The generalized Schoenflies theorem~\cite[Theorem~5]{Brown}
says that a sphere with such a neighborhood in $S^5$
bounds a ball on each side.
Consequently,
\[
|\calO|=|\hat{\calO}|\setminus\interior|\alpha|\cong B^5,
\]
with boundary $\partial|\calO|=|\partial\alpha|$.

Sending each $p_i$ to the corresponding $a_i$ 
and extending linearly over every proper input face 
gives a homeomorphism
$|\partial\calI|\to|\partial\alpha|$.
Both $|\calI|$ and $|\calO|$ are homeomorphic to $B^5$,
so we can extend this boundary map to a homeomorphism
$h:|\calI|\to|\calO|$:
after identifying both spaces with the standard ball,
send the center to the center and extend the boundary map
linearly along each radius.
On every proper input face, $h$ agrees with the linear map
just described, so it is carried by $\Delta$.
Being a homeomorphism, $h$ is continuous and finite-to-one.
Note that the extension need not be PL; in fact, we will show it cannot be.

Suppose towards a contradiction that a PL finite-to-one map
$g:|\calI|\to|\calO|$ carried by $\Delta$ exists.
We will extend $g$ to a PL finite-to-one map
$f:S^5\to|\hat{\calO}|$ of degree $\pm1$.
This contradicts Lemma~\ref{lem:suspension-degree},
which requires the degree of such a map to be divisible by $120$.
We first examine $g$ on the boundary of $\calI$.
Write $b=g|_{|\partial\calI|}$.
For every $I\subsetneqq[6]$ and $x\in|\sigma_I|$,
both $b(x)$ and $h(x)$ belong to the same simplex $|\alpha_I|$.
Moving along the straight segment from $b(x)$ to $h(x)$
therefore gives a homotopy within $|\partial\alpha|$.
Thus $b$ is homotopic to the boundary homeomorphism
$h|_{|\partial\calI|}$.
Degree is unchanged by homotopy, and a homeomorphism of spheres
has degree $1$ or $-1$, according to whether it preserves or reverses
orientation.
Hence $|\deg b|=1$.

Add a new vertex $c_\calI$ and attach the cone
$\{c_\calI\}*\partial\calI$ to $\calI$,
as shown in Figure~\ref{fig:poincare-task}(left).
The resulting complex is the boundary of the $6$-simplex
$\{c_\calI,p_1,\ldots,p_6\}$, hence a standard PL $5$-sphere.
Extend $g$ to a map $f:S^5\to|\hat{\calO}|$ by mapping $c_\calI$
to the barycenter $c_\alpha$ of $|\alpha|$
and each segment from a boundary point $x$ to $c_\calI$
linearly onto the segment from $b(x)$ to $c_\alpha$.

This extension is PL.
Indeed, subdivide the input simplex so that $g$ is linear
on each resulting simplex.
Then join each simplex of the boundary subdivision to $c_\calI$.
The extension is linear on every resulting cone simplex.

The extension is also finite-to-one.
Every point of $|\alpha|\setminus\{c_\alpha\}$ determines
a unique boundary point and a unique position on the segment
from that boundary point to $c_\alpha$.
Its preimages in the cone therefore correspond to the finitely
many preimages of that boundary point under $b$.
The center $c_\alpha$ has only $c_\calI$ as its preimage,
and the original input ball contributes only finitely many preimages
because $g$ is finite-to-one.

To compute the degree of $f$, choose
$y\in\interior|\alpha|\setminus\{c_\alpha\}$
whose preimages all lie in the interiors of $5$-simplices.
Such a point exists because $f$ is linear on each simplex,
so the images of the finitely many faces of dimension at most $4$
cannot fill the $5$-simplex $|\alpha|$.
We can therefore compute $\deg f$ by counting these preimages with their
orientation signs \cite[Proposition~2.30]{Hatcher2002}.

Since $g$ takes values in $|\calO|$ and $y$ lies outside $|\calO|$,
all preimages of $y$ lie in the attached cone.
Let $z$ be the point where the ray from $c_\alpha$ through $y$
meets $|\partial\alpha|$, so that the preimages of $y$ under $f$
correspond exactly to the preimages of $z$ under $b$.
The cone extension applies $b$ in the boundary directions and
preserves the radial coordinate, so corresponding preimages have
the same local orientation signs, up to a common sign determined
by the chosen orientations.
Counting these signs therefore gives $|\deg f|=|\deg b|=1$.

But $f:S^5\to|\hat{\calO}|$ is PL and finite-to-one,
so Lemma~\ref{lem:suspension-degree} requires its degree to be
divisible by $120$, contradicting $|\deg f|=1$
(Figure~\ref{fig:poincare-task}(right)).
Finally, Lemma~\ref{lem:solvability implies map} shows that a wait-free
solution would yield a PL finite-to-one map carried by $\Delta$,
which we have just ruled out.
\end{proof}

\section{More Details for the M\"{o}bius Untangle Task}
\label{sec: Mobius}

In topological terms, the main difference between colorless and chromatic tasks is that input simplices in chromatic tasks are \emph{rigid}, i.e., one cannot map a set in $|\calI|$ into a lower-dimensional set in $|\calO|$. 
With three processes, this is the core problem with articulation points~\cite{AttiyaFPR2025};
in the general case, this is a result of our characterization, and concretely, requiring the finite-to-one property.

Here, we present a task that aims at better capturing rigidity.
In the \emph{M\"{o}bius Untangle} task 
(from Figure~\ref{fig:mobius-intro})
$\calI$ is a chromatically-triangulated M\"{o}bius strip, where the triangulation contains a ``central line'', a path along the strip.
The output complex $\calO$ is an annulus with a similar triangulation as the M\"{o}bius strip; both are created from triangulated rectangles, glued differently.
The carrier map $\Delta$ enforces the central line of $\calI$ to be mapped to the center line of $\calO$, and otherwise has only the restrictions imposed by the colors.

\begin{figure}[bt]
	\centering
    \includegraphics[scale=.6]{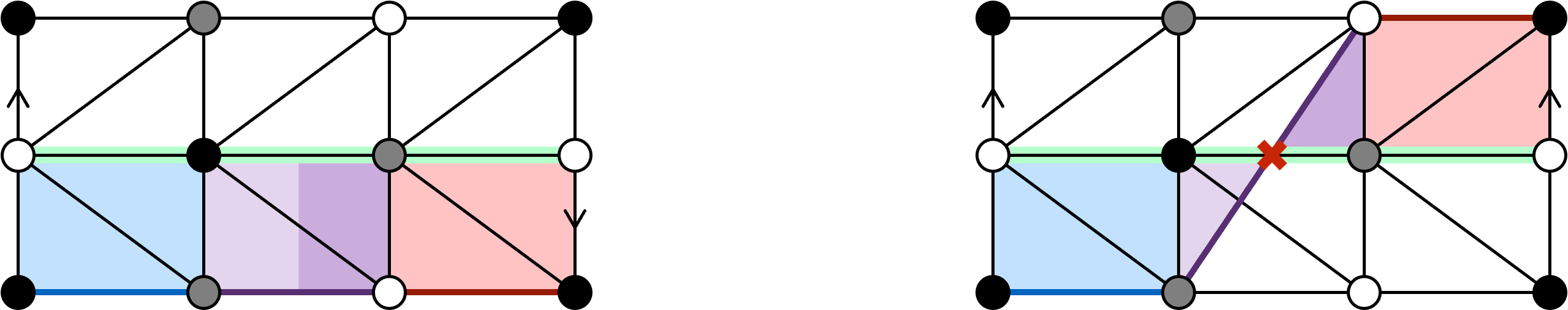}
    \caption{A Continuous Map for the M\"{o}bius Untangle Task. Selected regions and their images are marked.
    Any horizontal line in the purple area must contain at least one point that is mapped to the point marked with a red cross, hence this point does not satisfy the finite-to-one property.}
	\label{fig:mobius-continuous}

    \bigskip    
	\centering
    \includegraphics[scale=.6]{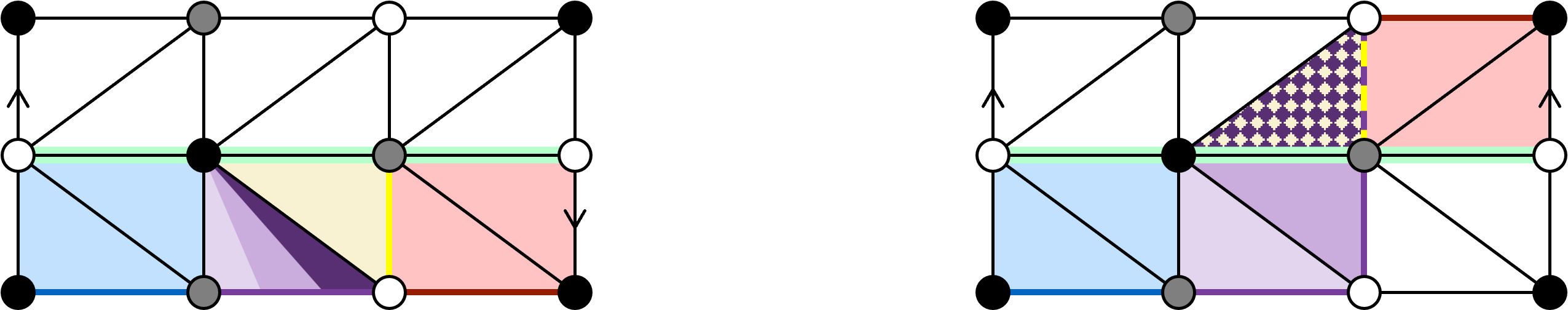}
    \caption{A PL map for the M\"{o}bius Untangle Task that is finite-to-one. Selected regions and their images are marked.}
	\label{fig:mobius-pl}
\end{figure}

If the task were colorless, it would be solvable.
To see this, consider a continuous map that ``twists'' the area around one of the center line edges (see Figure~\ref{fig:mobius-continuous}).
This map, however, is not finite-to-one.
Indeed, the rigidity of chromatic tasks makes the solvability of this task questionable: can one ``twist'' $\calI$ into $\calO$ while respecting $\Delta$ and \emph{preserving the colors}?

With our characterization, we know that it suffices to find a PL map that is finite-to-one, while ignoring the colors. Such a map indeed exists, as depicted in Figure~\ref{fig:mobius-pl}, and hence the task is wait-free solvable.

We note that the task has only three processes, so its solvability could have also been decided using the procedure described in~\cite{AttiyaFPR2025}.
This procedure, however, starts by duplicating vertices that have multiple preimages under $\Delta$. 
In the M\"{o}bius untangle task, each vertex on the boundary of $\calO$ would have been duplicated three times, for a total of 21 vertices in the deformed $\calO$. 
Only then one can try and check whether a continuous map from $\calI$ to the deformed $\calO$ exists. 

\addcontentsline{toc}{section}{References}
\bibliographystyle{alpha}
\bibliography{solvability-refs}

\end{document}